\documentclass[a4paper, twocolumn]{article}

\usepackage[T1,T2A]{fontenc}
\usepackage[utf8]{inputenc}
\usepackage[english]{babel}

\usepackage[left=1.5cm, right=1.5cm, top=2.3cm, bottom=2.3cm]{geometry}

\usepackage{amssymb}
\usepackage{amsmath}
\usepackage{mathrsfs}
\usepackage{upgreek}
\usepackage{physics}
\usepackage{dsfont}

\DeclareMathOperator*{\mean}{mean}

\usepackage{cuted}
\usepackage{stfloats}

\usepackage[dvipsnames]{xcolor}
\usepackage{pgfplots}
\pgfplotsset{compat=1.9}
\usepackage{graphicx}
\usepackage[export]{adjustbox}
\usepackage{multirow}
\usepackage{float}
\usepackage{caption}
\usepackage{subcaption}
\usepackage{wrapfig}
\usepgfplotslibrary{colormaps}
\usepackage{cuted}  

\usepackage{tikz}
\tikzset{>=stealth}
\usetikzlibrary{calc}
\usetikzlibrary{angles, quotes}
\usetikzlibrary{math}
\usepgflibrary{patterns}
\usepackage{ifthen}
\usetikzlibrary{perspective, 3d}
\usetikzlibrary{decorations.pathmorphing}
\usetikzlibrary{positioning}
\usetikzlibrary{arrows.meta, decorations.markings, patterns.meta}
\usetikzlibrary{tikzmark,decorations.pathreplacing}
\usetikzlibrary{hobby}
\usetikzlibrary{fadings}
\usetikzlibrary{backgrounds}

\usepackage{titling}
\usepackage{cite}

\title{
    \rule{0.9\linewidth}{1pt}
    Global Topology Optimization of a Bayer Color Sorter\\Using Deep Learning Surrogates
    \\[-0.4cm]\rule{0.9\linewidth}{1pt}
}
\date{2026}
\author{
    Evgeniy Levdik, Matteo Albani, Edmondo Trentin\\
    University of Siena, Italy
}

\begin{document}

\twocolumn[
  \maketitle

  \begin{center}
    \section*{Abstract}
  \end{center}

  \begin{minipage}{\textwidth}
    This paper investigates the use of deep-learning surrogate models for efficient global topology optimization of photonic devices. We apply this approach to the design of a Bayer color sorter—a periodic metalens that focuses RGB light onto different photodetectors to improve image sensor performance. Conventional design methods rely on computationally expensive rigorous electromagnetic simulations, which limit the extent of topology exploration and often restrict optimization to local search. We demonstrate that a feedforward neural network can accurately map the geometric parameters of nanopillar-based metalenses to their scattered electromagnetic fields, while a Fourier neural operator can predict the scattering properties of metalenses with arbitrary geometries. These lightweight, differentiable surrogate models enable global exploration of lens topologies, accelerating objective-function gradient evaluations by factors of 5000 and 250 for the two models, respectively. The most promising designs are then refined using rigorous simulations. With this approach, we obtain a Bayer color sorter with a focusing efficiency of 65\%, placing it among the most efficient single-layer, foundry-compatible designs reported to date.

  \end{minipage}

  \vspace{0.7cm}
]

\section{Introduction}

\begin{figure*}[b]
    \centering
    \begin{minipage}[t]{0.45\linewidth}
        \centering
        \includegraphics[height=4.1cm]{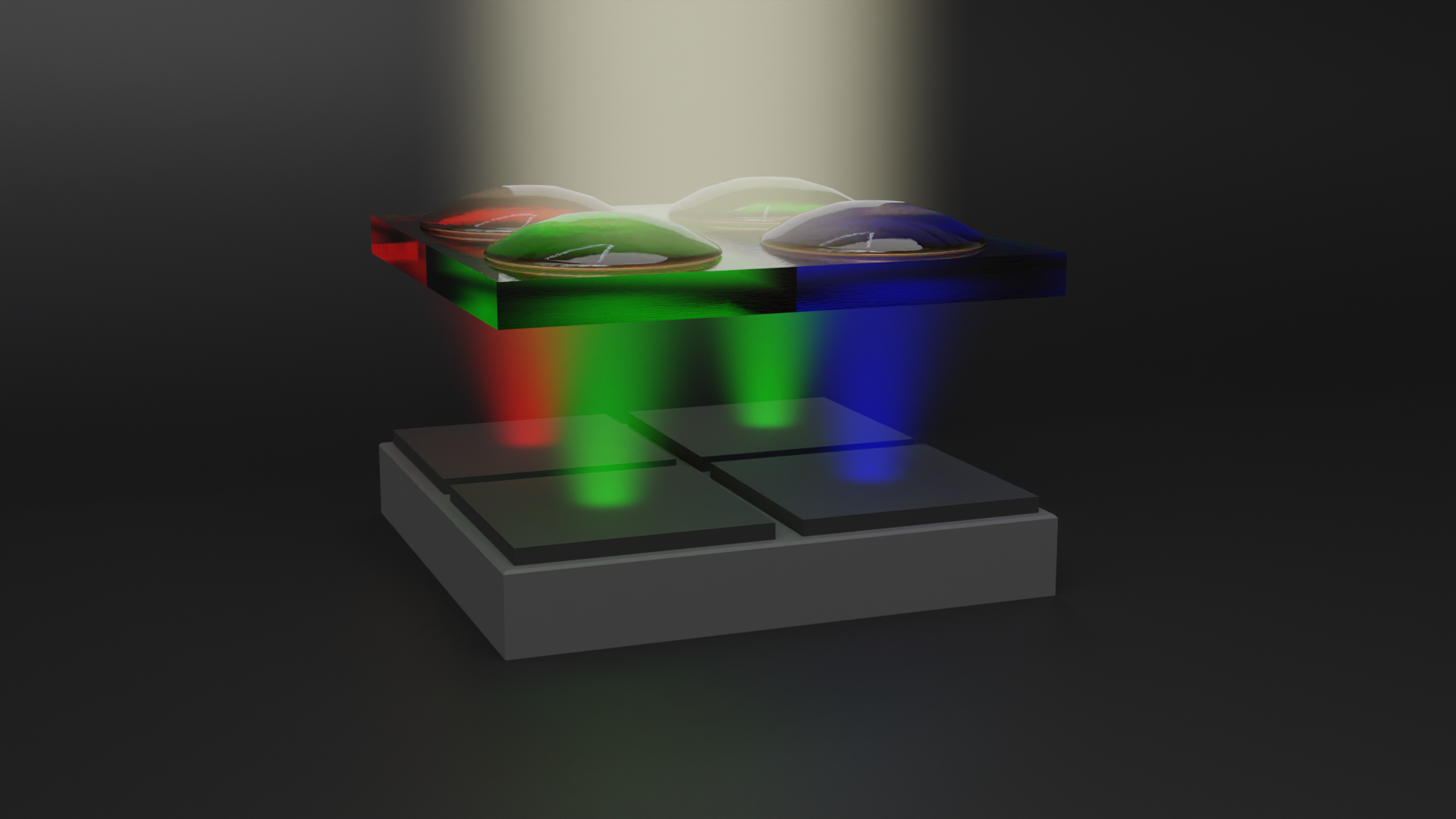}
        \begin{tikzpicture}[
            overlay, thick,
            every node/.style={font=\footnotesize}
        ]
            \def\r{0.05}
            \def\notecolor{lightgray}
            \fill[\notecolor] (-5.1, 3) coordinate (a1) circle (\r);
            \draw[\notecolor] (a1) -- ++(-0.5, 0.25) -- ++(-1.6, 0) node[above right, xshift=-3pt] {Microlens};
            \fill[\notecolor] (-5.1, 2.65) coordinate (a2) circle (\r);
            \draw[\notecolor] (a2) -- ++(-0.5, 0) -- ++(-1.6, 0) node[above right, xshift=-3pt] {Color filter};
            \fill[\notecolor] (-5.1, 1.6) coordinate (a3) circle (\r);
            \draw[\notecolor] (a3) -- ++(-0.5, 0.25) -- ++(-1.6, 0) node[above right, xshift=-3pt] {Detector};
        \end{tikzpicture}
    \end{minipage}
    \begin{minipage}[t]{0.45\linewidth}
        \centering
        \includegraphics[height=4.1cm]{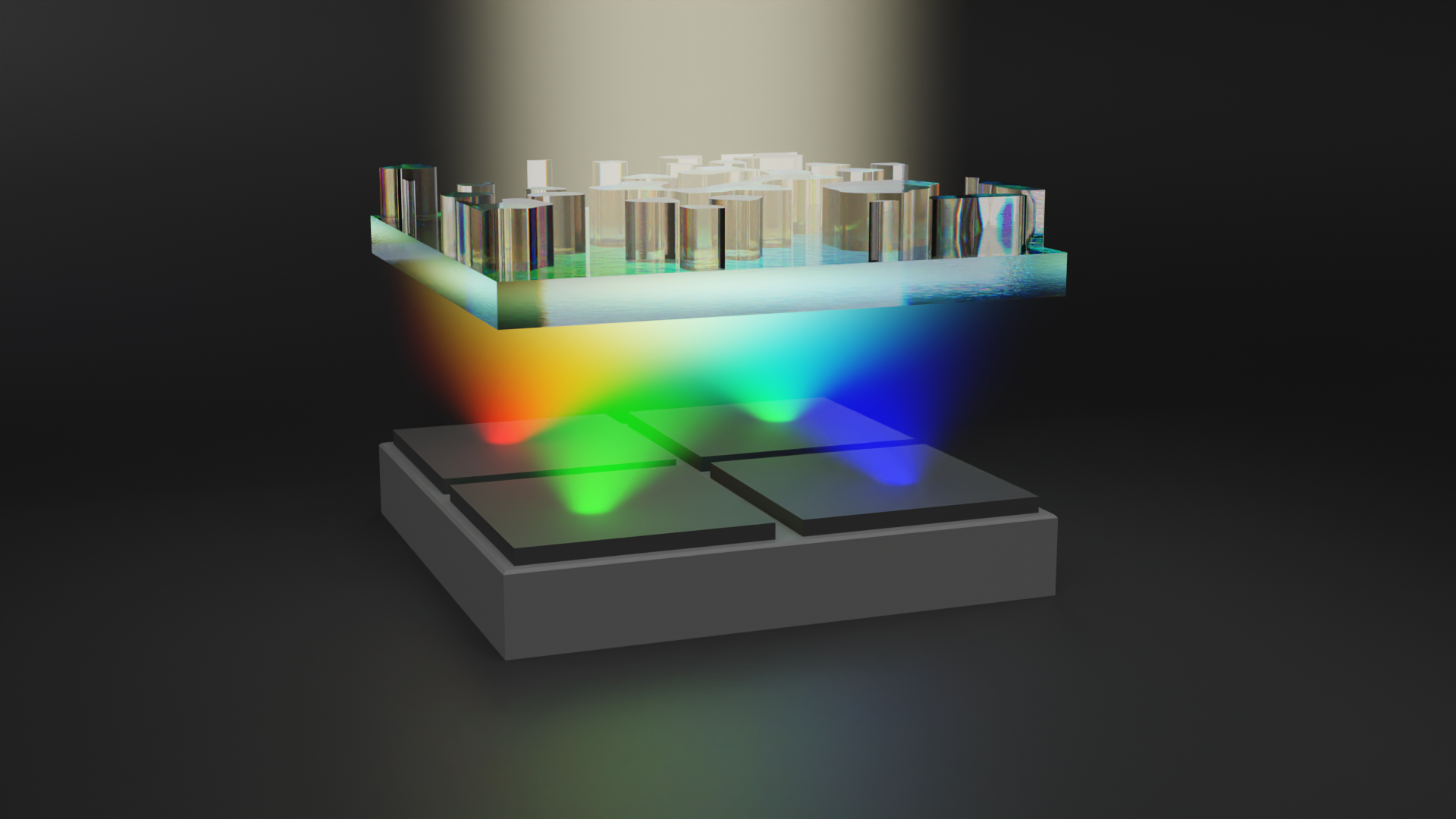}
        \begin{tikzpicture}[
            overlay, thick,
            every node/.style={font=\footnotesize}
        ]
            \def\r{0.05}
            \def\notecolor{lightgray}
            \fill[\notecolor] (-2.3, 3) coordinate (a1) circle (\r);
            \draw[\notecolor] (a1) -- ++(0.65, 0.25) -- ++(1.3, 0) node[above left, xshift=3pt] {Metalens};
            \fill[\notecolor] (-2.3, 2.7) coordinate (a2) circle (\r);
            \draw[\notecolor] (a2) -- ++(0.65, 0) -- ++(1.3, 0) node[above left, xshift=3pt] {Substrate};
            \fill[\notecolor] (-2.3, 1.6) coordinate (a3) circle (\r);
            \draw[\notecolor] (a3) -- ++(0.65, 0.25) -- ++(1.3, 0) node[above left, xshift=3pt] {Detector};
        \end{tikzpicture}
    \end{minipage}
    \captionsetup{justification=centering}
    \caption{Unit cell of an image sensor with Bayer photodetector arrangement.\\Conventional color filtering (left) and metalens-based color sorting (right).}
    \label{fig:bayer-filter-vs-sorter}
\end{figure*}
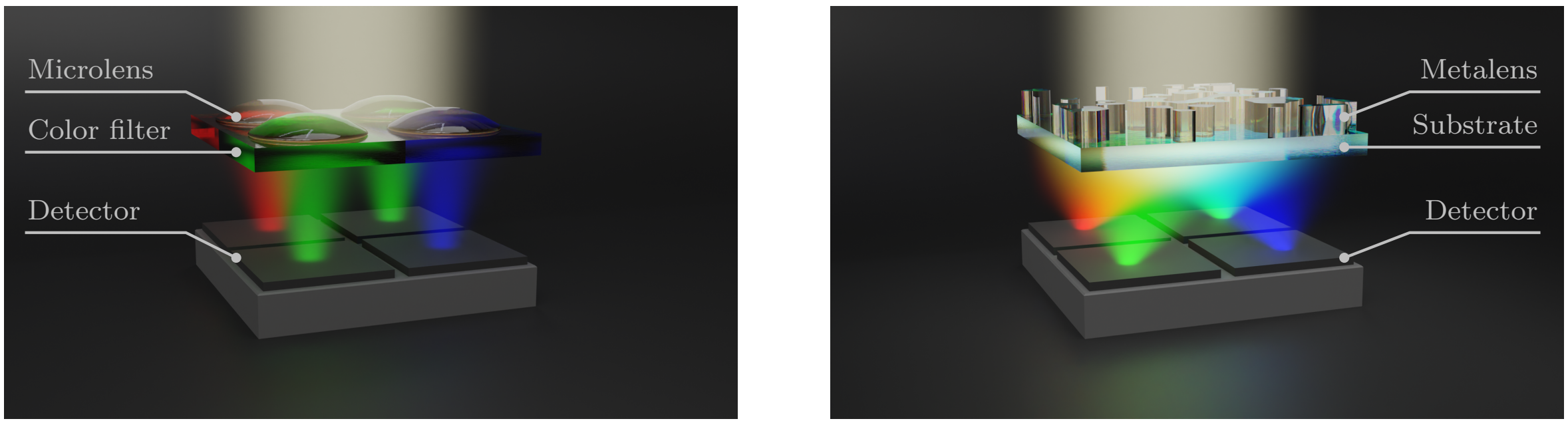

Photonic devices that can manipulate light at the subwavelength scale have moved closer to mass production for commercial applications in recent years. Along with the development of their design methods, increasingly diverse and sophisticated applications have emerged. In this work, we consider a specific application: the Bayer color sorter --- a periodic metalens that focuses RGB colors onto different photodetectors to improve the light sensitivity of image sensors. The first working Bayer color sorter was presented by Miyata and others in 2021 \cite{Miyata2021-bayer-sorter}, and several alternative designs have been proposed since then \cite{Zou2022-bayer-sorter,Hsu2025-bayer-sorter,Kim2024-bayer-sorter,Schubert2024-challenges}.

The idea behind the Bayer sorter is simple. Image sensors typically consist of square pixels, each containing four photodetectors (one red, two green, and one blue). This configuration is shown in Fig.~\ref{fig:bayer-filter-vs-sorter} and was introduced by Bryce Bayer, from whom the name originates. To separate colors, current sensors use color filters placed on top of the photodetectors~\cite{Gouveia201416}. These filters absorb light of unwanted colors, resulting in an energy efficiency of only 33\%, as 67\% of the incident power is filtered out.

Advances in nanophotonics have enabled the development of metamaterials --- structures with tailored wavelength-scale features that, among other properties, allow light of different wavelengths to be manipulated differently~\cite{10.1021/acsphotonics.3c00457}. A Bayer lens array, unlike a Bayer filter array, is a metalens that focuses light of a specific color onto the corresponding photodetector. As a result, significantly less optical power is lost, leading to improved sensor sensitivity. The total Bayer sorter efficiency is usually defined as the fraction of incident optical power focused onto the corresponding photodetector, averaged over the red (650~nm), green (550~nm), and blue (450~nm) wavelengths.

The design of a Bayer color sorter (and photonic devices in general) is a challenging task. While some works report designs with near-perfect efficiency \cite{Catrysse2022-perfect-sorter}, such devices are typically too complex to be manufactured. All experimentally demonstrated Bayer sorters reported so far share a common overall geometry: a single-layer structure, usually made of SiN, fabricated on top of a silica glass substrate. This geometry is compatible with standard semiconductor foundry processes such as CMOS. Under this geometric constraint, the Bayer sorter design problem reduces to the optimization of a two-dimensional lens cross section that maximizes focusing efficiency. The devices presented so far have been obtained using different optimization methodologies.

The design proposed by Miyata and others \cite{Miyata2021-bayer-sorter} consists of an array of nanopillars designed using geometrical-optics approximations and a phase-library approach. While intuitive, this approach is inaccurate at subwavelength scales and restricts the design space through the nanopillar parameterization. Zou and others \cite{Zou2022-bayer-sorter} instead used a square-pixel grid, while Hsu and others \cite{Hsu2025-bayer-sorter} considered an extremely simple structure consisting of only four cylindrical nanopillars. Both designs were optimized using a rigorous electromagnetic solver combined with a genetic algorithm. More recently, freeform topology optimization with gradient-based methods has also been explored \cite{Kim2024-bayer-sorter, Schubert2024-challenges}. A comparison of these approaches and their resulting designs is given in Table~\ref{tab:existing-designs-comparison}. These works illustrate two largely independent choices in Bayer sorter design: the parameterization of the lens topology and the optimization method.

\bgroup
\renewcommand{\arraystretch}{1.5}
\setlength{\tabcolsep}{4pt}
\begin{table*}[b]
    \def\imgw{3cm}
    \centering
    \begin{tabular}{|c|c|c|c|c|}
        \hline
        \textbf{Name} & Miyata 2021 \cite{Miyata2021-bayer-sorter} & Zou 2022 \cite{Zou2022-bayer-sorter} & Hsu 2025 \cite{Hsu2025-bayer-sorter} & Kim 2024 \cite{Kim2024-bayer-sorter} \\\hline
        \textbf{Topology} & \includegraphics[width=\imgw,valign=c]{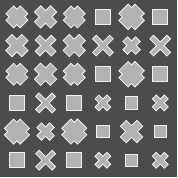} & \includegraphics[width=\imgw,valign=c]{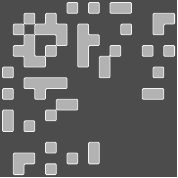} & \includegraphics[width=\imgw,valign=c]{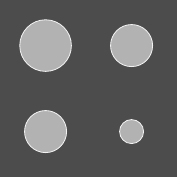} & \includegraphics[width=\imgw,valign=c]{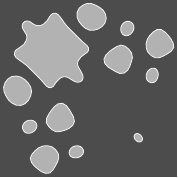} \\\hline
        \textbf{Method} & Geometrical Optics & Genetic Algorithm & Genetic Algorithm & Gradient Descent \\\hline
        \textbf{Pixel size} & 0.84 $\upmu$m & 1.0 $\upmu$m & 0.8 $\upmu$m & 0.6 $\upmu$m \\\hline
        \textbf{Efficiency} & 51\% & 55\% & 46\% & 57\% \\\hline
        \textbf{Min. length} & $\approx$50 nm & small & 223 nm & $\approx$50 nm \\\hline
    \end{tabular}
    \caption{Comparison of previously reported Bayer color sorter designs and their performance.}
    \label{tab:existing-designs-comparison}
\end{table*}
\egroup

Although a variety of Bayer sorter designs exist, different pixel sizes and other optical system-specific parameters require the sorter to be redesigned for each application. Therefore, a robust and efficient design method is needed. Existing approaches differ mainly in two aspects: the parametrization of the lens unit-cell topology (nanopillars, square grids, or freeform structures) and the optimization method (global but slow genetic algorithms versus local and relatively fast gradient-based optimization). A common limitation of current design methods is their reliance on computationally heavy rigorous optical simulations. While this is suitable for local optimization, such as gradient-based methods, it significantly limits global topology exploration.

A modern and efficient approach to accelerating complex PDE solvers, and consequently the design of photonic devices, is deep neural network surrogate modeling \cite{Hammond:19,Freire:23,Yannick2023-fno-inverse-design,Pestourie2020}. Neural models trained on datasets generated by rigorous Maxwell solvers have been shown to predict the optical response of a system with good accuracy. The resulting lightweight, analytically differentiable models can then be used in place of full electromagnetic simulations during optimization, potentially speeding up the process by orders of magnitude.

Among the deep neural network architectures used for operator learning, the Fourier neural operator has shown particularly strong performance \cite{Li2021-fno}. Given the periodic nature of the problem, it is natural to use an architecture that learns solutions to PDEs in Fourier space. However, architectures as simple as deep feedforward neural networks~\cite{Goodfellow2016-deep-learning} can already provide effective surrogates for low-dimensional parameterizations.

The accuracy of a surrogate model comes at a computational cost, since improving its predictive performance generally requires more training data and/or more sophisticated architectures. Existing approaches have sought to obtain accurate surrogate predictions, allowing the models to replace rigorous simulations throughout the optimization process. For example, recent work has demonstrated direct prediction of adjoint gradients using neural operators, enabling iterative optimization without repeated full-wave simulations \cite{Kang2026-neural-adjoint}. In contrast, we argue that a surrogate does not need to accurately reproduce the electromagnetic response across the entire design space to be useful for inverse design. It can instead be used to explore a large number of candidate designs, with the most promising ones then refined using the rigorous solver.

In this work, we develop and demonstrate a surrogate-assisted optimization approach for Bayer color sorters, combining neural network models with rigorous electromagnetic simulations. The surrogate models are trained on datasets generated using the rigorous solver and are chosen according to the complexity of the lens parameterization. We use a deep feedforward neural network for low-parametric nanopillar geometries and a Fourier neural operator for freeform lens geometries. We demonstrate that this approach makes large-scale exploration of freeform topologies practical, with 250,000 surrogate gradient evaluations followed by rigorous refinement, and obtain a final design with a focusing efficiency of 65\%.

The paper is organized as follows. We first describe the physical setup, rigorous simulation, analytical calculation of the focusing efficiency, and the general optimization framework. We then demonstrate the approach using low-parametric nanopillar lenses as a proof of concept, before extending it to the more general case of freeform lens geometries. Finally, we discuss the results and their implications for photonic device design.

\section{Physical Setup and Simulation}

While in reality CMOS image sensors are complicated electro-optical systems, for the design purposes the setup is significantly simplified. To allow for a fair comparison with existing design methods, we adopt a simplified model of the same type as in \cite{Miyata2021-bayer-sorter,Zou2022-bayer-sorter,Hsu2025-bayer-sorter,Kim2024-bayer-sorter,Schubert2024-challenges}.

In this section we define the physical setup and parameters of the color sorter. Then we present the rigorous simulation technique, and discuss the general optimization pipeline.

\subsection{Physical Setup}
\begin{figure}[htb]
    \centering
    \begin{tikzpicture}[thick, scale=1.]
    \draw[thin, dashed, gray] (-3.5, -0.6) -- (1.5, -0.6);
    \draw[thin, dashed, gray] (-3.5, 0) -- (1.5, 0);
    \draw[thin, dashed, gray] (-3.5, 0.5) -- (1.5, 0.5);
    \draw[thin, dashed, gray] (-3.5, -2) -- (1.5, -2);
    \draw[thin, dashed, gray] (-3, 0.8) -- (-3, -2.3);
    \draw[thin, dashed, gray] (1, 0.8) -- (1, -2.3);

    \begin{scope}[draw=black!30, fill=black!30]
        \filldraw (-0.95-2, 0) rectangle (-0.65-2, 0.5);
        \filldraw (-0.5-2, 0) rectangle (0-2, 0.5);
        \filldraw (0.25-2, 0) rectangle (0.45-2, 0.5);
        \filldraw (0.6-2, 0) rectangle (0.95-2, 0.5);
    \end{scope}
    \fill[black!70] (-1-2, -0.6) rectangle (1-2, 0);
    \draw[black!70] (-1-2, -0.6) -- (1-2, -0.6);
    \draw[black!70] (-1-2, 0) -- (1, 0);
    
    \node[fill=white, inner sep=2pt] at (-2, -0.3) {\footnotesize Substrate};
    \node[fill=white, inner sep=2pt] at (-2, 0.25) {\footnotesize Metalens};
    \node[above, yshift=-0.05cm] at (-2, -2) {\footnotesize Detectors};
    
    \begin{scope}[draw=black!30, fill=black!30]
        \filldraw (-0.95, 0) rectangle (-0.65, 0.5);
        \filldraw (-0.5, 0) rectangle (0, 0.5);
        \filldraw (0.25, 0) rectangle (0.45, 0.5);
        \filldraw (0.6, 0) rectangle (0.95, 0.5);
    \end{scope}
    \fill[black!70] (-1, -0.6) rectangle (1, 0);
    \draw[black!70] (-1, -0.6) -- (1, -0.6);
    \draw[black!70] (-1, 0) -- (1, 0);

    \draw[Red!50, pattern={north west lines}, pattern color=Red!50] (-3cm+0.4pt,-2) rectangle ++(1cm-0.8pt,-0.2);
    \draw[Green!50, pattern={north west lines}, pattern color=Green!50] (-2cm+0.4pt,-2) rectangle ++(1cm-0.8pt,-0.2);
    \draw[Red!50, pattern={north west lines}, pattern color=Red!50] (-1cm+0.4pt,-2) rectangle ++(1cm-0.8pt,-0.2);
    \draw[Green!50, pattern={north west lines}, pattern color=Green!50] (0.4pt,-2) rectangle ++(1cm-0.8pt,-0.2);

    \draw[decorate, decoration={snake, amplitude=.7mm, segment length=4mm}, ->] (-0.3, 1.4) -- (-0.3, 0.6) node[midway, left] {$\vb{E}^\text{i}$};
    \draw[decorate, decoration={snake, amplitude=.7mm, segment length=4mm}, ->] (0.3, 0.6) -- (0.3, 1.4) node[midway, right] {$\vb{E}^\text{r}$};
    \draw[decorate, decoration={snake, amplitude=.7mm, segment length=4mm}, ->] (0, -0.7) -- (0, -1.5) node[midway, left] {$\vb{E}^\text{t}$};

    \draw[thin, dashed, gray] (-1, 0.8) -- (-1, -2.3);

    \draw[<->, thin] (-3.2, 0.5) -- (-3.2, 0) node[midway, left] {\footnotesize $h$};
    \draw[<->, thin] (-3.2, -0.6) -- (-3.2, 0) node[midway, left] {\footnotesize $H$};
    \draw[<->, thin] (-3.2, -0.6) -- (-3.2, -2) node[midway, left] {\footnotesize $d$};
    \draw[<->, thin] (-3, 0.7) -- (-1, 0.7) node[midway, above] {\footnotesize $L$};

    \draw[->, thin] (1., -0.6) -- ++(0.4, 0) node[above, yshift=-1pt] {\footnotesize$x$};
    \draw[->, thin] (1., -0.6) -- ++(0, -0.4) node[right, xshift=-2pt] {\footnotesize$z$};
\end{tikzpicture}
    \hfill
    \input{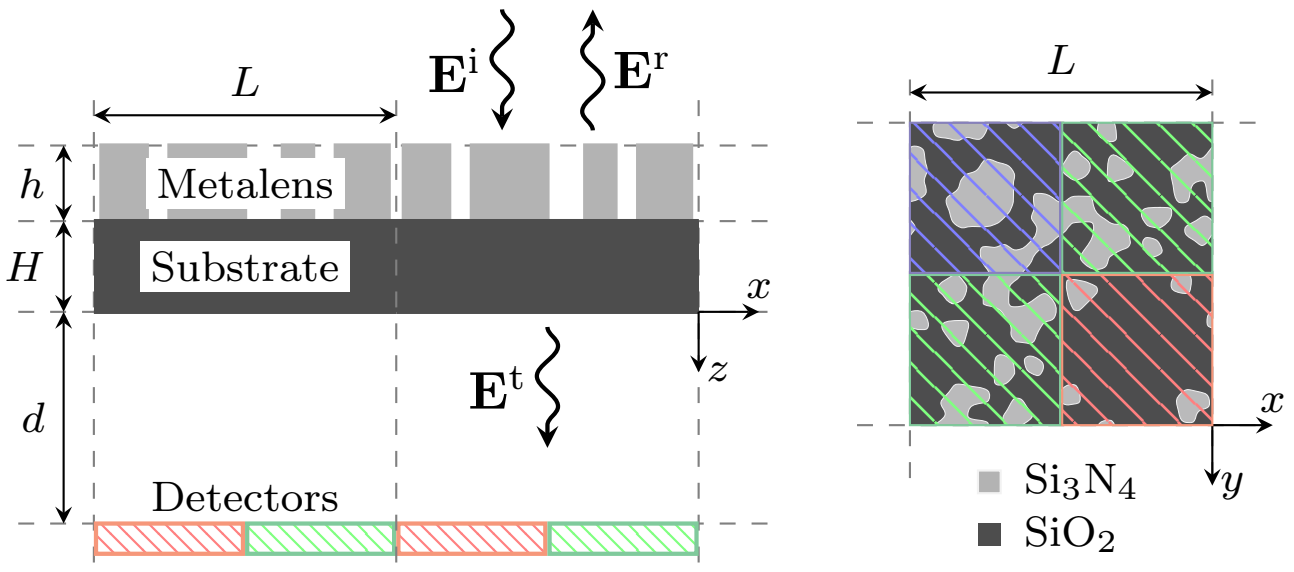}
    \caption{Schematic of the Bayer color sorter unit cell in side view (left) and top view (right). The period of the structure is $L$ = 2~$\upmu$m (corresponding to 1~$\upmu$m photodetector size), metalens feature height $h$ = 500~nm, substrate height $H$ = 600~nm, detector offset $d$ = 3.5~$\upmu$m.}
    \label{fig:unit-cell-scheme}
\end{figure}

We consider a Bayer color sorter to be a dielectric metasurface made of silicon nitride (Si$_3$N$_4$), infinitely periodic in $x$ and $y$ directions and uniform along $z$, placed on a silica glass substrate (SiO$_2$). The unit cell, corresponding to a single image pixel, is schematically shown in Fig.~\ref{fig:unit-cell-scheme}.

This structure is illuminated with a normal plane wave, propagating along $z$ axis. Since the system is periodic, incident, transmitted and reflected fields are naturally expressed as amplitudes of Floquet-Fourier waves. Transmitted field is received by four square detectors placed in the focal plane parallel to the lens. Detector offset $d$ is usually much larger than the wavelength, so we only consider propagating waves when calculating the detected field. Detectors themselves are not a part of the simulation, instead fields are projected to the focal plane.

For general purpose imaging, the sensor's optical response is ideally polarization-independent. To ensure this under unpolarized incidence, we consider lenses that are symmetrical along a unit cell diagonal. Later we only consider a single polarization of incidence, while transmitted and reflected waves can have arbitrary polarization.

\subsection{Differentiable simulation}

In order to train a deep neural network surrogate model that mimics the behavior of a rigorous Maxwell solver, such a solver is needed to generate the training data. Since the problem is periodic in two dimensions and piecewise-uniform along the third, the Fourier modal method (FMM) was used in this work, as it is generally efficient for such setups.

Photonic device inverse design methods based on local optimization require the rigorous simulation to be differentiable. Although differentiation is not needed for training a neural network surrogate, it was later used to compare our method with existing ones, as well as for local rigorous refinement of the obtained solutions.

We used FMMAX \cite{Schubert2023-fmmax}, an FMM implementation in JAX --- a Python library for high-performance computing that supports automatic differentiation. This is achieved by tracing simulation functions down to basic arithmetic operations and computing gradients using the chain rule.

FMM simulations are in the frequency domain. Each evaluation of the lens focusing efficiency requires three simulations: for red (650 nm), green (550 nm) and blue (450 nm) free-space wavelengths $\lambda$.

Each simulation takes the permittivity distribution of the lens cross-section $\varepsilon(x,y)$ and outputs the amplitudes of Floquet-Fourier harmonics of the transmitted and reflected fields $\hat{\vb{E}}^\text{r}_{nm}$, $\hat{\vb{E}}^\text{t}_{nm}$, where $\hat{\vb{E}}_{nm} = [\hat{E}_{x,nm}; \hat{E}_{y,nm}; \hat{E}_{z,nm}]^T$. Each harmonic is a plane wave with wave vector $\vb{k}_{nm} = [k_{x,n}; k_{y,m}; k_{z,nm}]^T$, where
\begin{equation*}
    k_{x,n} = \frac{2\pi n}{L} \quad k_{y,m} = \frac{2\pi m}{L} \quad k_0 = \frac{2\pi}{\lambda}
\end{equation*}
\begin{equation*}
    k_{z,nm} = \sqrt{k_0^2 - k_{x,n}^2 - k_{y,m}^2}
\end{equation*}

While the simulation uses a truncated infinite sum over $n$ and $m$, only a finite number $N$ of waves with real $k_z$ propagate power. So at the focal plane $z=d$ the electric field is defined as:
\begin{equation*}
    \vb{E}(x, y) = \sum\limits_{(n, m)\in\mathcal{P}} \hat{\vb{E}}_{nm} e^{i(k_{x,n}x + k_{y,m}y)}
    \label{eqn:fourier-sum}
\end{equation*}
\begin{equation*}
    \mathcal{P} = \left\{(n,m) \,|\, k_{z,nm}\in\mathbb{R}\right\}
\end{equation*}

The whole simulation pipeline has to be developed with care to ensure correct gradient computation. Importantly, the discretization of the lens cross-section $\varepsilon(x,y)$ must be performed with interpolation on the edges of the structure. Although $\varepsilon$ can only take binary values (either SiN or void), pixelated cross-sectional image must have continuous values to ensure differentiability.

\subsection{Focusing efficiency}
In order to formulate the Bayer sorter metalens design problem as an optimization problem, the efficiency of the lens has to be defined as a single scalar. It is usually defined as $\eta_\text{rgb} = \text{avg}(\eta_\text{r}, \eta_\text{g}, \eta_\text{b})$, where color-wise efficiencies are the fractions of incident power $P_\text{inc}$ focused onto the corresponding photodetectors.

Denote the unit cell $\mathcal{U} = [0, L]\times[0, L]$, and the detector area $\mathcal{D}$. Then the detected power is:
\begin{equation*}
    P_\mathcal{D} = \int\limits_\mathcal{D} S_z(x,y) \, \dd{S} = \int\limits_\mathcal{U} \mathds{1}_\mathcal{D} S_z(x,y) \dd{S}
\end{equation*}
where $\mathds{1}_\mathcal{D}$ is the indicator function of $\mathcal{D}$, and $S_z$ is the time-average Poynting vector component parallel to the direction of propagation:
\begin{equation*}
    S_z(x,y) = \frac{1}{2} \Re[E_{x} H^*_{y} - E_{y} H^*_{x}]
    \label{eqn:sz}
\end{equation*}

Then the color-wise focusing efficiency is $\eta = P_\mathcal{D} / P_\text{inc}$. The integration of $S_z$ is usually done numerically, but this process requires sampling electric and magnetic fields with fine resolution. In this work we derive an analytical formula that allows computing the efficiency quickly and reliably directly from the amplitudes of Floquet-Fourier waves.

Denote $\alpha = (n, m)$, $\beta = (n', m')$. The magnetic field of a plane wave $\hat{\vb{H}}_\alpha = (\vb{k}_\alpha \times \hat{\vb{E}}_\alpha) / (Z_0 k_0)$, where $Z_0$ is the impedance of free space. Substituting this and the electric field Fourier expansion into $S_z$ gives:
\begin{equation*}
    S_z(x,y) = \frac{1}{2 Z_0} \Re
    \!\!\!\sum\limits_{\alpha,\beta\in\mathcal{P}}\!\!
    \hat{\vb{E}}^\dag_\beta \vb{K}_{\alpha\beta} \hat{\vb{E}}_\alpha
    \, e^{i(k_{x,\Delta n} x + k_{y,\Delta m} y)}
\end{equation*}
where $\Delta n = n-n'$, $\Delta m = m-m'$, $\cdot^\dag$ represents the Hermitian adjoint, and:
\begin{equation*}
    \vb{K}_{\alpha\beta} = \frac{1}{k_0} \begin{bmatrix}
        k_{z\beta} & 0 & 0 \\
        0 & k_{z\beta} & 0 \\
        -k_{x\beta} & -k_{y\beta} & 0
    \end{bmatrix}
\end{equation*}

The integration then becomes:
\begin{equation*}
    P_\mathcal{D} = \frac{1}{2 Z_0} \Re
    \!\!\!\sum\limits_{\alpha,\beta\in\mathcal{P}}\!\!
    \hat{\vb{E}}^\dag_\beta \vb{K}_{\alpha\beta} \hat{\vb{E}}_\alpha
    \int\limits_\mathcal{U}
    e^{i(k_{x,\Delta n} x + k_{y,\Delta m} y)} \mathds{1}_\mathcal{D} \dd{S}
\end{equation*}

Notice that the integration reduces to the Fourier coefficients of $\mathds{1}_\mathcal{D}$:
\begin{equation*}
    \Theta_\alpha = \frac{1}{L^2} \int\limits_\mathcal{U}
    e^{-i(k_{x\alpha} x + k_{y\alpha} y)} \mathds{1}_\mathcal{D} \dd{S}
\end{equation*}

For the rectangular detector areas considered here, the aperture is separable and its Fourier coefficients therefore have the usual analytical sinc form. The power finally reduces to:
\begin{equation*}
    P_\mathcal{D} = \frac{L^2}{2 Z_0} \Re
    \!\!\!\sum\limits_{\alpha,\beta\in\mathcal{P}}\!\!
    \hat{\vb{E}}^\dag_\beta \left[ \Theta_{\beta-\alpha} \vb{K}_{\alpha\beta} \right] \hat{\vb{E}}_\alpha
\end{equation*}

The total power through the unit cell $P_\mathcal{U}$ can be calculated in a similar way, but due to orthogonality of the Fourier modes:
\begin{equation*}
    P_\mathcal{U} = \frac{L^2}{2 Z_0 k_0} \sum\limits_{\alpha\in\mathcal{P}} k_{z\alpha} |\hat{\vb{E}}_\alpha|^2
\end{equation*}

If the incident normal plane wave has a unit amplitude $|\hat{\vb{E}}^\text{i}_{00}| = 1$, the total power is $P_\text{inc} = L^2 / (2 Z_0)$, and the focusing efficiency becomes:
\begin{equation*}
    \eta = \Re \!\!\!\sum\limits_{\alpha,\beta\in\mathcal{P}}\!\!
    \hat{\vb{E}}^\dag_\beta \left[ \Theta_{\beta-\alpha} \vb{K}_{\alpha\beta} \right] \hat{\vb{E}}_\alpha
\end{equation*}

This reduces the computation of the focusing efficiency to a simple quadratic form of the Fourier amplitudes, abolishing the need for numerical integration.

\subsection{Optimization pipeline}
With the simulation and the focusing efficiency formula in place, the final step is actually defining the lens topology parametrically and optimizing it. Both nanopillar-based lenses and freeform lenses are defined in a similar fashion.

We start from a vector of geometric parameters $\vb{x}$. This vector defines the lens cross-section in some continuous way: $\varepsilon(x,y) = \tau(\vb{x})$, where $\tau$ is a differentiable topology parametrization function. The cross-section is then discretized and passed to the rigorous FMM solver three times with red, green and blue incident waves. This produces Fourier amplitudes of the propagating transmitted electric field $\hat{\vb{E}} = [\hat{\vb{E}}_{nm}]_{(n,m)\in\mathcal{P}}$ and allows computing the average focusing efficiency $\eta_\text{rgb}$.

It's usually insufficient to simply optimize $\eta_\text{rgb}$ with respect to the geometric parameters $\vb{x}$ because not all values of $\vb{x}$ define manufacturable lenses. The optimization is usually constrained. In this work we implement this with an additional term $\mathcal{L}$ that penalizes violating the manufacturing constraints. The final optimization objective function is $u = \eta_\text{rgb} - \gamma \mathcal{L}$ with a tunable penalty parameter $\gamma$. Such form of constrained optimization is not strict, and specific manufacturing constraints may or may not be satisfied based on the value of $\gamma$. But in practice it's usually possible to come up with a reasonable $\gamma$ which balances optimizing the efficiency and minimizing constraints violation. If fixed $\gamma$ is insufficient, it can be gradually increased during the optimization until the constraints are satisfied \cite{mdobook}.

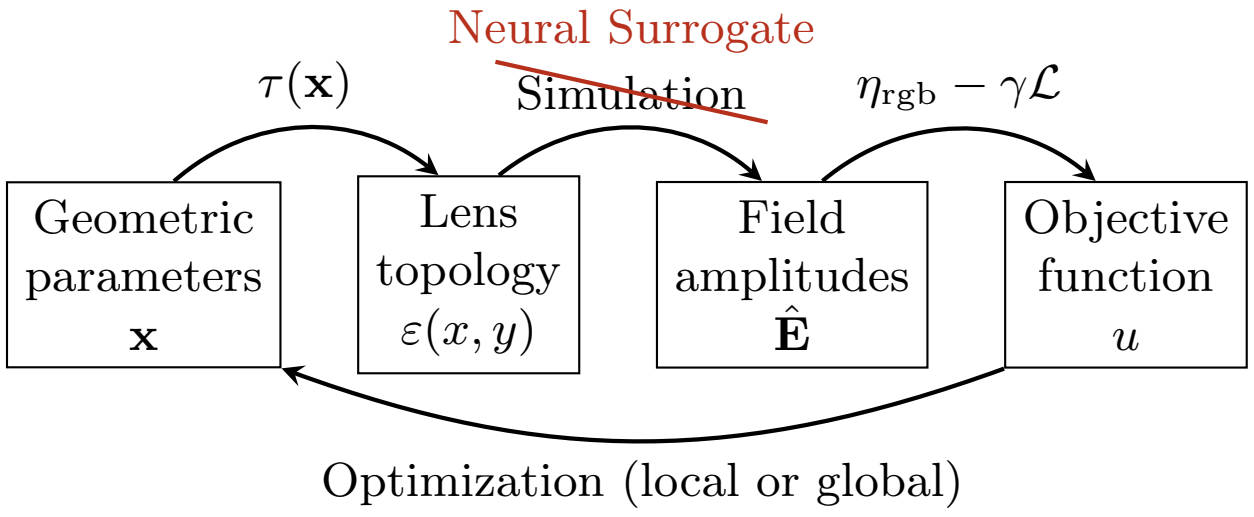
\begin{figure}[htb]
    \centering
    \begin{tikzpicture}[
        scale=1,
        boxnode/.style={draw=black},
        every node/.style={font=\small, align=center}
    ]
        \def\dx{0.5}
        \node[boxnode] (node1) at (0, 0) {Geometric\\parameters\\$\vb{x}$};
        \node[boxnode, right] (node2) at ($(node1.east) + (\dx, 0)$) {Lens\\topology\\$\varepsilon(x,y)$};
        \node[boxnode, right] (node3) at ($(node2.east) + (\dx, 0)$) {Field\\amplitudes\\$\hat{\vb{E}}$};
        \node[boxnode, right] (node4) at ($(node3.east) + (\dx, 0)$) {Objective\\function\\$u$};

        \draw[->, thick] ($(node1.north) + (0.2, 0)$) to[bend left=40] node[midway, above] {$\tau(\vb{x})$} ($(node2.north) - (0.2, 0)$);
        \draw[->, thick] ($(node2.north) + (0.2, 0)$) to[bend left=40] node[midway, above] (simnode) {Simulation} ($(node3.north) - (0.2, 0)$);
        \draw[->, thick] ($(node3.north) + (0.2, 0)$) to[bend left=40] node[midway, above] {$\eta_\text{rgb} - \gamma \mathcal{L}$} ($(node4.north) - (0.2, 0)$);

        \draw[BrickRed,thick] ($(simnode) + (-0.9, 0.2)$) -- ($(simnode) + (0.9, -0.2)$);
        \node[above,BrickRed,yshift=4pt] at (simnode) {Neural Surrogate};

        \draw[->, thick] (node4.south west) to[bend left=20] node[midway, below] {Optimization (local or global)} (node1.south east);
    \end{tikzpicture}
    \caption{Optimization pipeline for metalens inverse design. The forward evaluation maps geometric parameters $\vb{x}$ to the objective $u$. In this work, the computationally heavy rigorous simulation is replaced by a fast neural surrogate.}
    \label{fig:opt-pipeline-scheme}
\end{figure}

This finally maps $\vb{x} \mapsto u$, with all the steps including the simulation being differentiable, allowing efficient computation of the gradient $\nabla u = \partial u / \partial \vb{x}$. This allows for a local gradient descent optimization or a global one. The optimization pipeline is shown schematically in Fig.~\ref{fig:opt-pipeline-scheme}.

The computational cost of the forward simulation $\vb{x} \mapsto u$ depends strongly on the hardware, but is on the order of 1 s even with high-end GPU acceleration. This makes local optimization, which requires from a few hundreds up to more than a thousand simulations for this problem \cite{Kim2024-bayer-sorter}, feasible. However, the resonant nature of the fields in metalenses results in the objective function having many local maxima, making global optimization necessary to reliably explore the design space. Global optimization, in turn, typically requires substantially more objective function evaluations than local optimization. With rigorous simulations, this either leads to prohibitively long computation times or limits the number of topologies that can be explored within a given computational budget. The goal of this work is therefore to use a lightweight deep neural network surrogate to approximate the rigorous simulation and enable efficient global exploration of the design space.

\section{Low-parametric inverse design}
As a proof of concept, we start by designing simpler, more conventional metalenses made of nanopillars. Even though this significantly restricts the range of possible geometries, it was demonstrated in \cite{Hsu2025-bayer-sorter} that even four cylindrical nanopillars arranged in a $2 \times 2$ grid (one nanopillar directly above each photodetector) can achieve decent focusing efficiency, exceeding the performance of color filters.

In this case, the lens can be defined with only 3 geometric parameters, $\vb{x} = [x_\text{r}, x_\text{g}, x_\text{b}]^T$, representing the nanopillar diameters. There are 4 pillars, but the two above the green photodetectors have to be identical to ensure symmetry along a unit-cell diagonal and thus polarization-independent properties.

The manufacturing constraint in this case is that the pillars should not be thinner than some $w_\text{min}$. This is enforced using the following triangular penalty function:
\begin{equation*}
\mathcal{L} = \mean\limits_{i\in\{r,g,b\}}\left[\max\left(0; 1 - \left|\frac{2 x_i}{w_\text{min}}-1\right|\right)\right]
\end{equation*}

To establish a baseline for comparison with the new method, we first optimized the lens geometries locally using the rigorous differentiable simulation with random initializations. Optimization parameters are presented in Section~S3.

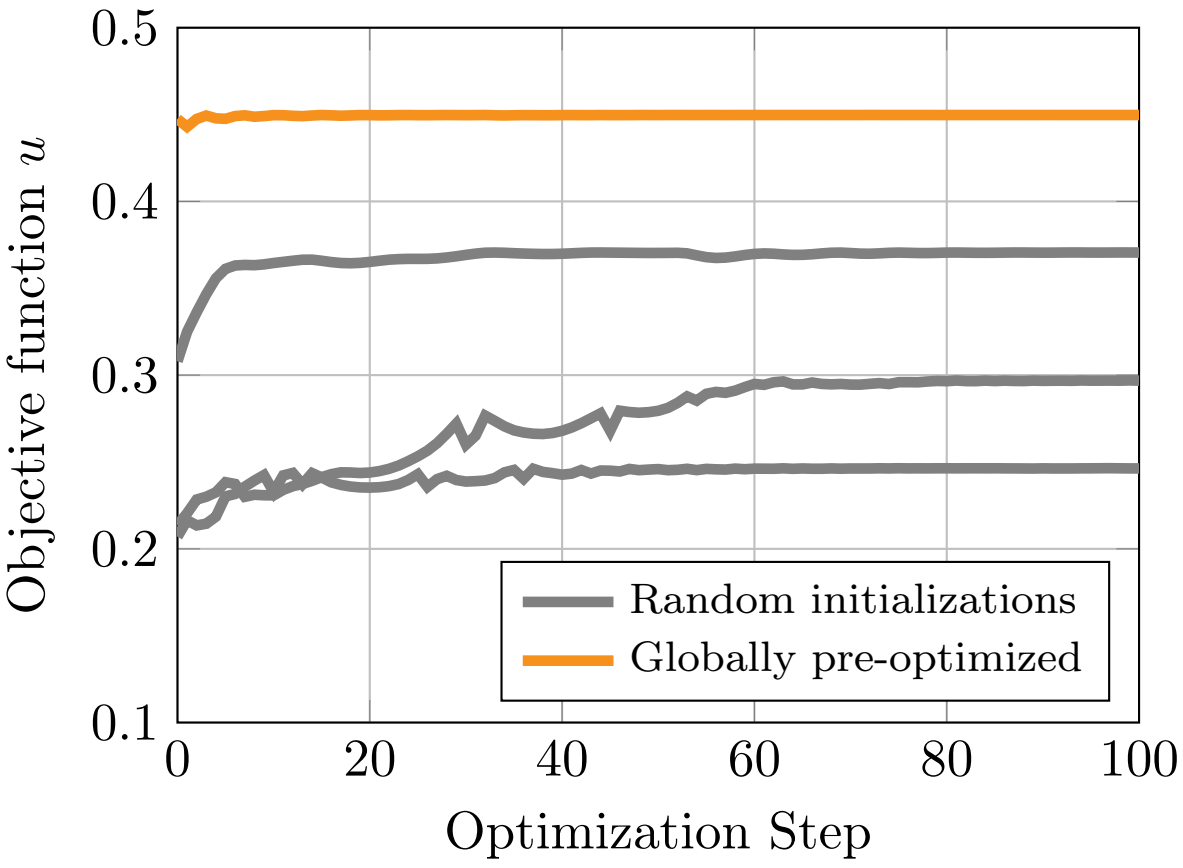
\begin{figure}[htb]
    \centering
    \begin{tikzpicture}
    \begin{axis}[
        width=0.9\linewidth,
        height=0.7\linewidth,
        xlabel={Optimization Step},
        ylabel={Objective function $u$},
        align=center,
        legend style={font=\footnotesize},
        legend pos=south east,
        legend style={cells={align=left}},
        legend cell align={left},
        grid=major,
        ymin=0.1, ymax=0.5,
        xmin=0, xmax=100,
    ]
        
    \addplot[
        color=gray,
        mark=none,
        line width=2pt,
    ] table {
0	0.20699331
1	0.21645805
2	0.21349552
3	0.21447209
4	0.21853304
5	0.23021853
6	0.23160848
7	0.23577431
8	0.23929372
9	0.24245429
10	0.23279032
11	0.24229309
12	0.24368367
13	0.23718488
14	0.24358678
15	0.24109718
16	0.23828988
17	0.23680386
18	0.2358644
19	0.23537122
20	0.2352597
21	0.235468
22	0.2360938
23	0.23729232
24	0.23965582
25	0.24298362
26	0.23569076
27	0.24013035
28	0.24204043
29	0.23961537
30	0.23871976
31	0.23896277
32	0.23933797
33	0.24074337
34	0.24402402
35	0.24542737
36	0.24033426
37	0.24609181
38	0.2442929
39	0.24357884
40	0.24270451
41	0.24329953
42	0.24537967
43	0.24333648
44	0.24509029
45	0.24500768
46	0.24453126
47	0.24600878
48	0.24528214
49	0.24563304
50	0.2459118
51	0.24528521
52	0.24549794
53	0.24608552
54	0.24532
55	0.24604124
56	0.24577764
57	0.24564219
58	0.24619226
59	0.24583301
60	0.24618185
61	0.2461426
62	0.2461119
63	0.24635166
64	0.24607377
65	0.2462818
66	0.24612117
67	0.24612081
68	0.24630019
69	0.24614279
70	0.24626403
71	0.24625406
72	0.24626112
73	0.24636674
74	0.24629192
75	0.24640274
76	0.24631093
77	0.246347
78	0.24632
79	0.24635598
80	0.24637459
81	0.24634491
82	0.24635659
83	0.24637686
84	0.24634555
85	0.24637651
86	0.24632978
87	0.24630508
88	0.24627155
89	0.24623689
90	0.24633393
91	0.24626696
92	0.24627373
93	0.24628024
94	0.24633299
95	0.24634719
96	0.24639234
97	0.24642894
98	0.24635606
99	0.2463079
100	0.2463024
    };

    \addplot[
        color=BurntOrange,
        mark=none,
        line width=2pt,
    ] table {
0	0.44745728
1	0.44294423
2	0.44746274
3	0.44942385
4	0.44782767
5	0.4475479
6	0.44912356
7	0.44956776
8	0.44873667
9	0.4491138
10	0.44965535
11	0.44962072
12	0.44927415
13	0.44908366
14	0.4494562
15	0.44973433
16	0.4495504
17	0.44934398
18	0.44949144
19	0.4496957
20	0.4496629
21	0.44954905
22	0.44958013
23	0.4496866
24	0.4497196
25	0.4496406
26	0.44962236
27	0.44968253
28	0.4497301
29	0.44968945
30	0.44964346
31	0.449689
32	0.44973993
33	0.4495694
34	0.4494837
35	0.44959337
36	0.4496643
37	0.44964144
38	0.44960356
39	0.44961292
40	0.44968173
41	0.449699
42	0.4496623
43	0.44965428
44	0.4497195
45	0.4496771
46	0.44967028
47	0.44968188
48	0.44973955
49	0.44972855
50	0.44970283
51	0.44973361
52	0.44973785
53	0.44972807
54	0.44972157
55	0.4497366
56	0.44973406
57	0.44972
58	0.44972703
59	0.44974598
60	0.4497362
61	0.44972062
62	0.44973028
63	0.4497437
64	0.44973445
65	0.44974124
66	0.44973847
67	0.44974145
68	0.44973534
69	0.44974598
70	0.44974166
71	0.44973373
72	0.4497653
73	0.44974586
74	0.44973654
75	0.44973487
76	0.44974232
77	0.44973946
78	0.4497429
79	0.4497146
80	0.4497423
81	0.4497486
82	0.44973356
83	0.44974273
84	0.44974154
85	0.44973952
86	0.4497406
87	0.44974488
88	0.4497392
89	0.44973013
90	0.44974148
91	0.44974956
92	0.44973868
93	0.44973975
94	0.44973716
95	0.44973868
96	0.44973975
97	0.44973716
98	0.44973868
99	0.44973975
100	0.44973716
    };

    \addplot[
        color=gray,
        mark=none,
        line width=2pt,
    ] table {
0	0.30792704
1	0.32494318
2	0.33615276
3	0.34661955
4	0.35575065
5	0.36119172
6	0.36310494
7	0.36344418
8	0.36328253
9	0.36375606
10	0.36455357
11	0.36520058
12	0.36585253
13	0.36643133
14	0.36648652
15	0.36583325
16	0.36507857
17	0.36454257
18	0.36439258
19	0.36463094
20	0.36517093
21	0.36584824
22	0.36645815
23	0.3667869
24	0.36693686
25	0.36691853
26	0.36694893
27	0.36719447
28	0.36772332
29	0.36840868
30	0.3692245
31	0.36994284
32	0.37046918
33	0.37057054
34	0.37043402
35	0.3701876
36	0.36998641
37	0.3698331
38	0.36972484
39	0.36973482
40	0.36987418
41	0.3701241
42	0.37038812
43	0.37056038
44	0.3705868
45	0.37053818
46	0.37048563
47	0.37042937
48	0.37036714
49	0.3703266
50	0.37033892
51	0.37036514
52	0.37043154
53	0.37008995
54	0.3689495
55	0.36791024
56	0.36744696
57	0.3676579
58	0.36832
59	0.3691485
60	0.3697928
61	0.37006378
62	0.36989725
63	0.36948776
64	0.36922026
65	0.36925453
66	0.36958513
67	0.3700682
68	0.37046695
69	0.37055337
70	0.37027305
71	0.36995488
72	0.3698784
73	0.37009835
74	0.37041625
75	0.37054548
76	0.3704309
77	0.3702898
78	0.3702647
79	0.3703811
80	0.37054905
81	0.3705727
82	0.37050575
83	0.370432
84	0.37040776
85	0.37045187
86	0.37052888
87	0.37059146
88	0.37058148
89	0.3705295
90	0.37050277
91	0.37051412
92	0.37057456
93	0.37060803
94	0.37059325
95	0.37055802
96	0.37054145
97	0.37057278
98	0.3706035
99	0.37059033
100	0.3705756
    };

    \addplot[
        color=gray,
        mark=none,
        line width=2pt,
    ] table {
0	0.21363556
1	0.22046885
2	0.22839615
3	0.23000512
4	0.23253557
5	0.23835918
6	0.23733935
7	0.22995399
8	0.23115003
9	0.23083894
10	0.23078004
11	0.23394477
12	0.23607121
13	0.2373454
14	0.2391508
15	0.2412645
16	0.24298096
17	0.24405009
18	0.24396066
19	0.24365573
20	0.24392384
21	0.24475697
22	0.2460643
23	0.24795875
24	0.25047815
25	0.25329238
26	0.25654018
27	0.26080543
28	0.26624262
29	0.27212363
30	0.26000923
31	0.26512164
32	0.27668107
33	0.2736432
34	0.2705234
35	0.26821482
36	0.26698142
37	0.26628333
38	0.26609856
39	0.26666966
40	0.26793432
41	0.2698631
42	0.27231959
43	0.27514786
44	0.27800798
45	0.26797578
46	0.27951425
47	0.27875942
48	0.2783487
49	0.2786733
50	0.2794734
51	0.2811338
52	0.2839973
53	0.28774065
54	0.28531772
55	0.28925878
56	0.29034072
57	0.28982908
58	0.2910868
59	0.29310805
60	0.29493895
61	0.29440844
62	0.29587805
63	0.29639417
64	0.2946714
65	0.2946636
66	0.29575694
67	0.2949475
68	0.29469192
69	0.29491657
70	0.29454744
71	0.29452142
72	0.29498756
73	0.2954026
74	0.29487535
75	0.29593176
76	0.295936
77	0.2958699
78	0.29633254
79	0.29665393
80	0.29650676
81	0.29690453
82	0.29655403
83	0.2965134
84	0.29684746
85	0.29658267
86	0.296816
87	0.29664648
88	0.2965934
89	0.29683322
90	0.29671246
91	0.29677266
92	0.29679376
93	0.29673535
94	0.29691833
95	0.29681388
96	0.29683065
97	0.2968641
98	0.2968143
99	0.2969566
100	0.2968397
    };

    \legend{Random initializations, Globally pre-optimized}

    \end{axis}
\end{tikzpicture}
    \caption{Convergence of rigorous gradient ascent for the nanopillar-based lens from random and surrogate-based initializations. Randomly initialized optimizations converge to different local maxima, while the surrogate-optimized initialization converges almost immediately to a substantially higher objective-function value.}
    \label{fig:nanopillar-optimization}
\end{figure}

The convergence of the objective function during this optimization process is shown in Fig. \ref{fig:nanopillar-optimization}. With different random initializations, the optimization converges, but to a different result each time. This clearly indicates that the objective function $u$ has many local maxima.

We then trained a deep neural network surrogate to approximate the rigorous FMM solver. The problem is intrinsically low-parametric: the lens is fully defined by three real-valued geometric parameters $\vb{x}$, while the scattered field is represented by a few hundred complex-valued Fourier amplitudes $\hat{\vb{E}}$. Such a relation can usually be well described with a simple deep feedforward neural network architecture, also called multilayer perceptron (MLP).

The surrogate MLP takes three input parameters, $x_\text{r}$, $x_\text{g}$, and $x_\text{b}$, and outputs the amplitudes of the transmitted and reflected Floquet--Fourier waves. Since neural networks conventionally operate with real-valued activations, each complex amplitude is represented by two neurons corresponding to its real and imaginary parts. It is important to note that only two components of the 3-vector $\hat{\vb{E}}_{nm}$ are independent. Therefore, we only consider $\hat{\vb{E}}_{\parallel,nm} = [E_{x,nm}, E_{y,nm}]^T$, and $E_{z,nm}$ is reconstructed from the relation $\vb{k}_{nm} \perp \hat{\vb{E}}_{nm}$.

The input parameters $x_i$ are normalized by the detector size $L/2$ to the range $[0,1]$. The output values are not normalized individually. Instead the predicted field amplitudes are rescaled so that the total transmitted and reflected powers satisfy $P^\mathrm{t}_{\mathcal U}+P^\mathrm{r}_{\mathcal U}=P_\mathrm{inc}$. Although the MLP could in principle learn to conserve power from the training data, we found empirically that explicitly enforcing power conservation gives better results. Otherwise, the lens optimization can exploit errors in the predicted power rather than optimize the actual focusing efficiency. In practice, we obtained the best results by applying the power normalization only when evaluating the MLP during lens optimization, while leaving the field amplitudes unnormalized during training.

We trained the MLP using supervised learning with backpropagation \cite{Goodfellow2016-deep-learning}. The training data were generated by running rigorous FMM simulations for randomly sampled, uniformly distributed inputs $\vb{x}$. An MLP with 6 hidden layers, 256 neurons and Gaussian Error Linear Unit (GELU) activation function~\cite{lee2023gelu} in each hidden layer was chosen via a proper random-search procedure~\cite{JMLR:v13:bergstra12a}. The training dataset contained 8192 input-output pairs $(\vb{x}, \hat{\vb{E}}^{\text{t,r}}_\parallel)$, while the validation dataset contained 128 samples.

The MLP turned out to have substantially more parameters than the number of training samples, and therefore it is at risk of overfitting whenever the training process is prolonged. To prevent overfitting, early stopping was used as a regularization method \cite{Goodfellow2016-deep-learning}. The MLP architecture and training details are presented in Section~S1.

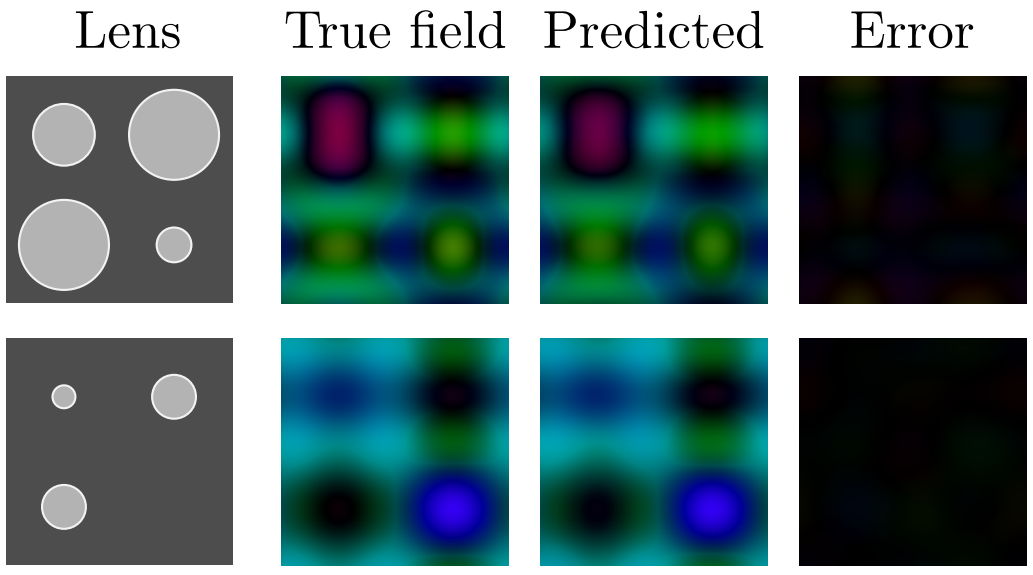
\begin{figure}[htb]
    \def\imgw{1.5cm}
    \centering
    \bgroup
    \renewcommand{\arraystretch}{1.5}
    \setlength{\tabcolsep}{3pt}
    \begin{tabular}{ccccc}
        Lens & True field & Predicted & Error\\
        \adjustbox{valign=c}{\begin{tikzpicture}[scale=1.5/1.03]
    \fill[black!70] (-0.015, -0.015) rectangle ++(1.03, 1.03);
    
    \begin{scope}[black!30, draw=black!5]
        \filldraw (0.25, 0.25) circle (0.81740224 / 4); 
        \filldraw (0.75, 0.75) circle (0.81740224 / 4); 
        \filldraw (0.25, 0.75) circle (0.56046987 / 4); 
        \filldraw (0.75, 0.25) circle (0.31566668 / 4); 
    \end{scope}
\end{tikzpicture}} & \includegraphics[width=\imgw,valign=c]{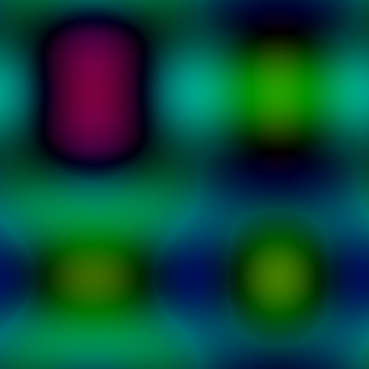} & \includegraphics[width=\imgw,valign=c]{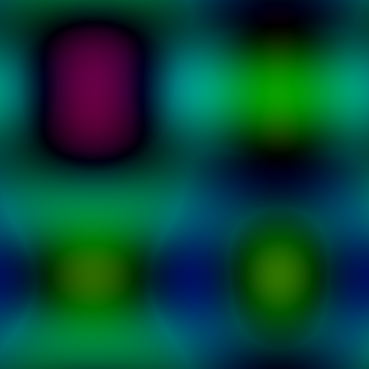} & \includegraphics[width=\imgw,valign=c]{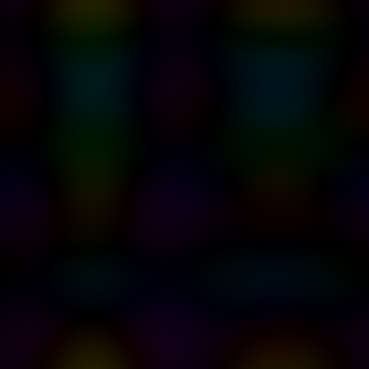} \\
        \\[-0.4cm]
        \adjustbox{valign=c}{\begin{tikzpicture}[scale=1.5/1.03]
    \fill[black!70] (-0.015, -0.015) rectangle ++(1.03, 1.03);
    
    \begin{scope}[black!30, draw=black!5]
        \filldraw (0.25, 0.25) circle (0.39821577 / 4); 
        \filldraw (0.75, 0.75) circle (0.39821577 / 4); 
        \filldraw (0.25, 0.75) circle (0.20792592 / 4); 
        \filldraw (0.75, 0.25) circle (0.0 / 4); 
    \end{scope}
\end{tikzpicture}} & \includegraphics[width=\imgw,valign=c]{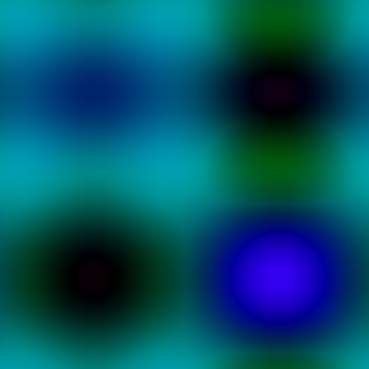} & \includegraphics[width=\imgw,valign=c]{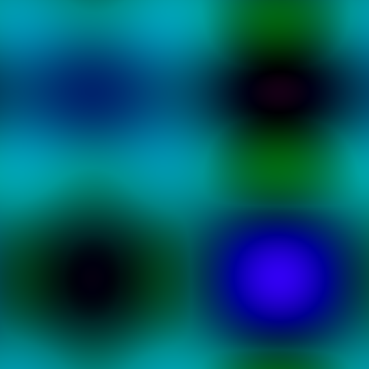} & \includegraphics[width=\imgw,valign=c]{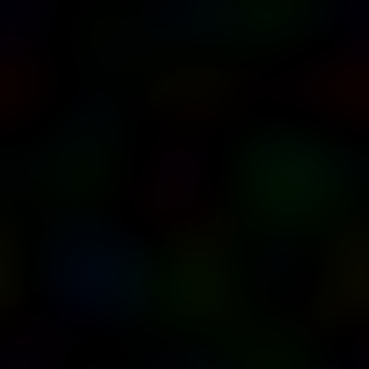}
    \end{tabular}
    \egroup
    \caption{Comparison of the FMM-simulated and MLP-predicted electric fields for two validation samples at the red wavelength. Only the component parallel to the incident field is shown, evaluated directly below the lens substrate and including only propagating waves. The complex fields are visualized using HSV plots, with hue representing phase and brightness representing field magnitude. The same normalization is used for all field plots.}
    \label{fig:mlp_validation}
\end{figure}

Figure \ref{fig:mlp_validation} compares the field predicted by the MLP with the corresponding FMM simulation for two samples from the validation dataset at the red wavelength. The predicted fields closely match the FMM results, and similar results are obtained for the green and blue wavelengths.

The surrogate is fully differentiable, allowing the gradient $\nabla u$ to be evaluated analytically. Importantly, the MLP surrogate is approximately 5000 times faster than the rigorous simulation. A single computation of the gradient $\nabla u$, with GPU acceleration and just-in-time compilation, takes 1.3~s with the rigorous FMM solver, compared to $2.6 \cdot 10^{-4}$~s with the MLP surrogate on the same machine. This speedup makes global optimization of the geometric parameters feasible using random-restart gradient ascent. A reasonably efficient solution was found by running 100 local optimizations with 100 ascent steps each, after which the best solution according to the MLP surrogate was selected.

However, surrogate predictions are not exact, and optimization can amplify their errors by driving the design toward regions where the surrogate overestimates the achievable performance. Therefore, the surrogate-optimized solution was used as the initialization for a final rigorous gradient ascent. Figure~\ref{fig:nanopillar-optimization} compares the rigorous optimization starting from a random initialization and from the surrogate-optimized solution. The latter converges almost immediately to a substantially higher objective function value, demonstrating the benefit of surrogate-based pre-optimization.

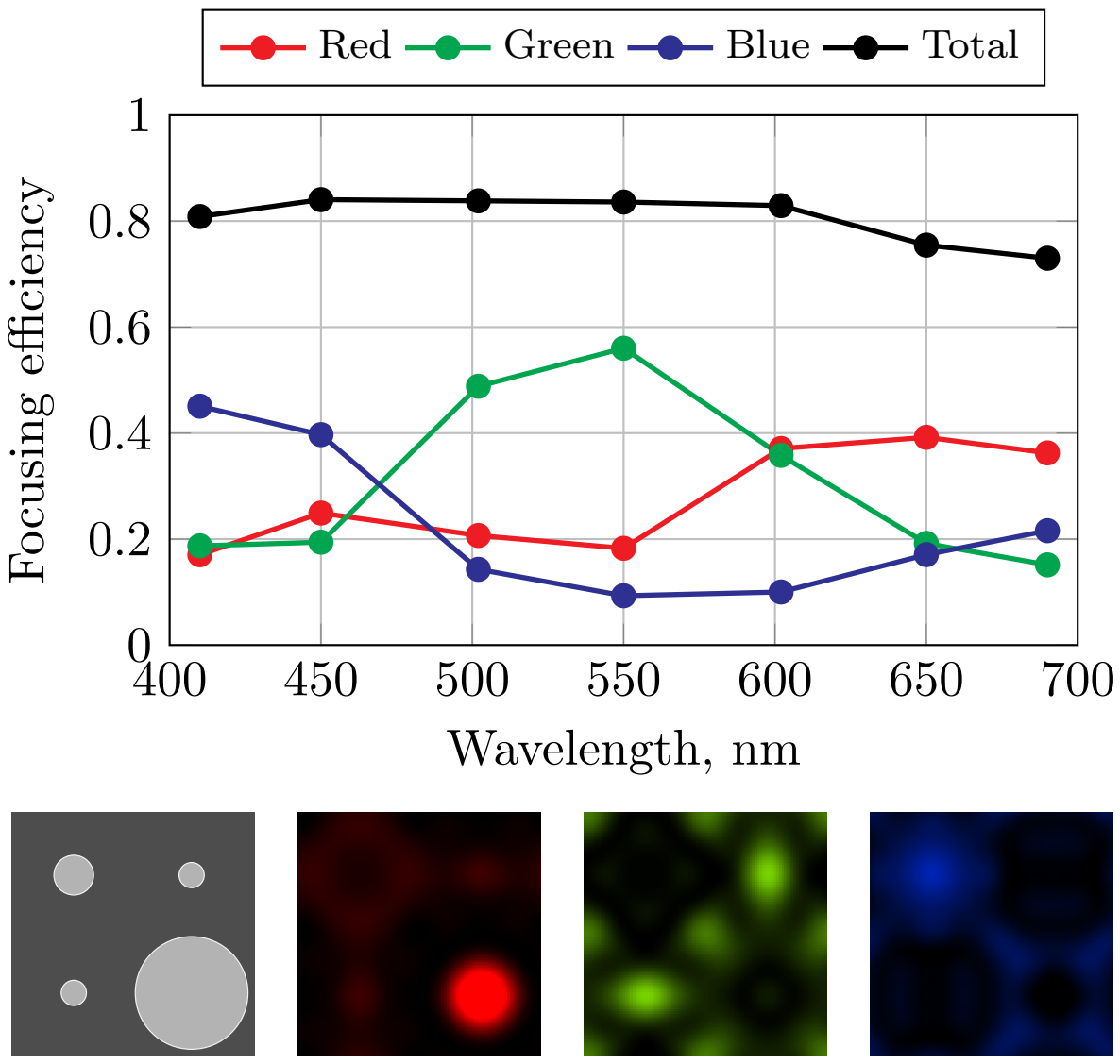
\begin{figure}[htb]
    \centering
    \begin{tikzpicture}
        \begin{axis}[
    width=0.9\linewidth,
    height=0.6\linewidth,
    xlabel={Wavelength, nm},
    ylabel={Focusing efficiency},
    align=center,
    legend style={font=\footnotesize},
    legend style={
        at={(0.5, 1.2)},
        anchor=north,
        cells={align=left}
    },
    legend columns = 4,
    legend cell align={left},
    grid=major,
    ymin=0., ymax=1.,
    xmin=400, xmax=700,
]

\addplot[
color=Red,
mark=*,
line width=1pt,
] table {
    410	0.17047396
    450	0.24913017
    502	0.20683424
    550	0.18263009
    602	0.37092188
    650	0.39204013
    690	0.3626398
};

\addplot[
color=Green,
mark=*,
line width=1pt,
] table {
    410	0.18727084
    450	0.19420698
    502	0.48835037
    550	0.56011635
    602	0.35797231
    650	0.19191136
    690	0.15142223
};

\addplot[
color=Blue,
mark=*,
line width=1pt,
] table {
    410	0.45080167
    450	0.39706534
    502	0.14294608
    550	0.09315658
    602	0.10025723
    650	0.17067146
    690	0.2158456
};

\addplot[
color=black,
mark=*,
line width=1pt,
] table {
    410	0.80854647
    450	0.84040249
    502	0.83813069
    550	0.83590302
    602	0.82915142
    650	0.75462295
    690	0.72990763
};

\legend{Red, Green, Blue, Total}

\end{axis}
    \end{tikzpicture}
    \begin{tikzpicture}
        \node {
            \includegraphics[width=1.7cm]{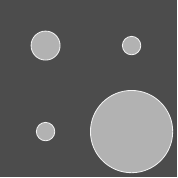}
            \hspace{2pt}
            \includegraphics[width=1.7cm]{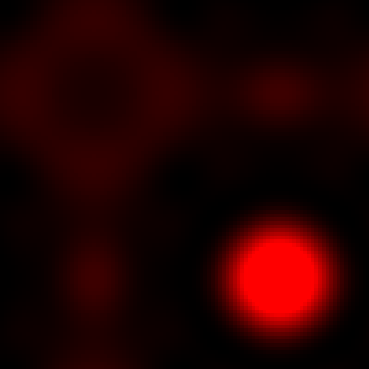}
            \hspace{2pt}
            \includegraphics[width=1.7cm]{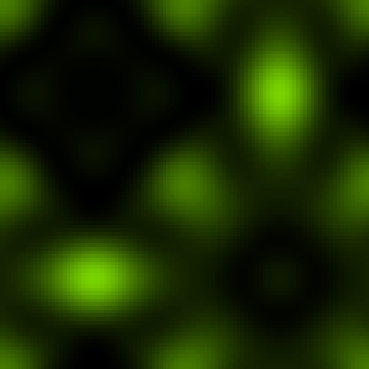}
            \hspace{2pt}
            \includegraphics[width=1.7cm]{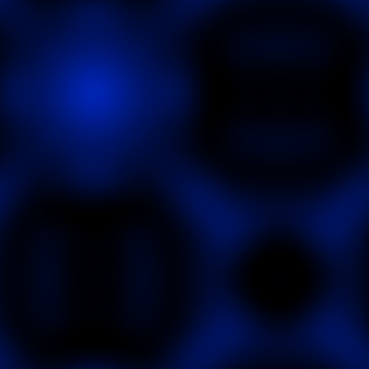}
        };
    \end{tikzpicture}
    \caption{Final nanopillar lens design (bottom left) and its spectral performance. The top plot shows the relative power focused onto the RGB photodetectors (the two green detectors are combined) and the total transmitted power as functions of wavelength. Bottom: field intensity at the detector plane for the RGB wavelengths.}
    \label{fig:nanopillar-spectrum}
\end{figure}

The final design is defined by $x_\text{r} = 956$~nm, $x_\text{g} = 214$~nm, and $x_\text{b} = 337$~nm. Figure~\ref{fig:nanopillar-spectrum} shows the spectral performance of the design, evaluated using the FMM. The nanopillar-based lens clearly separates the RGB colors onto the corresponding photodetectors, and its efficiency exceeds that of conventional color filters (25\% for red and blue and 50\% for green, assuming no reflection), with an average efficiency of $\eta_\text{rgb} = 0.45$, comparable to that reported in \cite{Hsu2025-bayer-sorter}.

The nanopillar-based geometry, however, is clearly restrictive, and many lenses with higher efficiency have been reported. In the next section, we discuss the design of arbitrarily shaped lenses.

\section{Freeform inverse design}
\begin{figure}[htb]
    \centering
    \begin{tikzpicture}[
        every node/.style={align=center,font=\small}
    ]
        \def\nodesep{0.5cm}

        \node[inner sep=0] at (0, 0) (params) {\includegraphics[width=2.5cm]{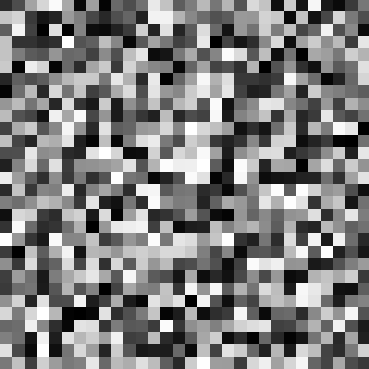}};
        \node[above] at (params.north) {Parameter\\matrix $\vb{x}$};

        \node[right, inner sep=0] at ($(params.east) + (\nodesep, 0)$) (gaussianvalues) {\includegraphics[width=2.5cm]{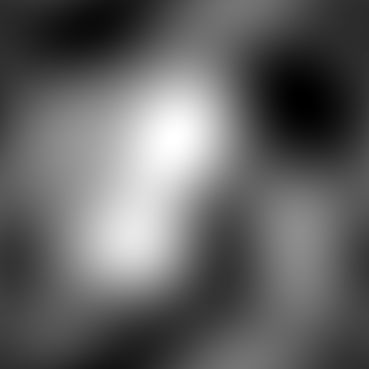}};
        \node[above] at (gaussianvalues.north) {Continuous\\values $\overline{\vb{x}}$};

        \draw[->, >=Latex, very thick] (params.south) to[bend right] node[midway, below] {Gaussian convolution} (gaussianvalues.south west);

        \node[right, inner sep=0] at ($(gaussianvalues.east) + (\nodesep, 0)$) (pattern) {\includegraphics[width=2.5cm]{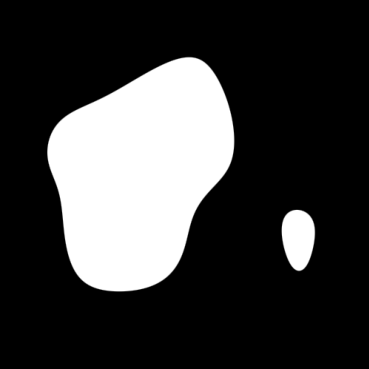}};
        \node[above] at (pattern.north) {Lens\\topology $\boldsymbol{\rho}$};

        \draw[->, >=Latex, very thick] (gaussianvalues.south east) to[bend right] node[midway, below] {Soft binarization} (pattern.south);
    \end{tikzpicture}
    \vspace{0.5cm}

    \begin{tikzpicture}
        \def\nodesep{0.5cm}

        \node[inner sep=0] at (0, 0) (initial) {\includegraphics[width=2.5cm]{freeform_pattern.png}};

        \node[right, inner sep=0] at ($(initial.east) + (\nodesep, 0)$) (eroded) {\includegraphics[width=2.5cm]{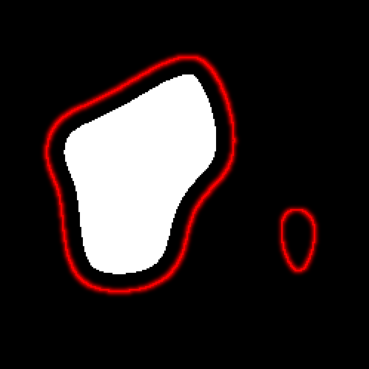}};

        \draw[->, >=Latex, very thick] (initial.south) to[bend right] node[midway, below] {Erode} (eroded.south west);

        \node[right, inner sep=0] at ($(eroded.east) + (\nodesep, 0)$) (expanded) {\includegraphics[width=2.5cm]{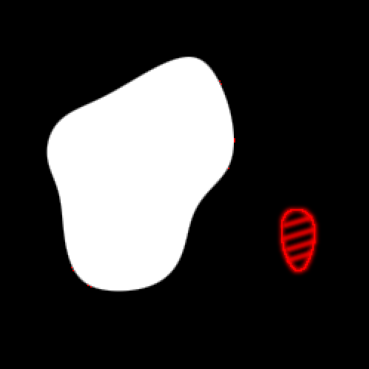}};

        \draw[->, >=Latex, very thick] (eroded.south east) to[bend right] node[midway, below] {Expand} (expanded.south);
    \end{tikzpicture}
    \caption{Freeform parametrization scheme (top) and manufacturing constraint violation detection (bottom). Invalid area (striped) is subtracted from the objective function during optimization as a penalty.}
    \label{fig:freeform-scheme}
\end{figure}

Arbitrary geometries that satisfy manufacturing constraints can be defined using a so-called freeform topology parameterization technique \cite{Hammond2021-constrained-design}. In this case, the geometric parameters $\vb{x}$ form a matrix with the same dimensions as the target pixelated permittivity distribution $\boldsymbol{\varepsilon}$. The parameters are first smoothed by Gaussian convolution and then softly binarized. This results in the lens topology $\boldsymbol{\rho}$, with values of 1 representing filled regions and 0 representing voids. Values between 0 and 1 occur in the transition regions between filled and void areas, ensuring continuity of the parameterization. Finally, the dielectric permittivity is defined as $\varepsilon_{ij} = 1 + (\varepsilon_\text{SiN} - 1) \rho_{ij}$. The parameterization process is schematically shown in Figure~\ref{fig:freeform-scheme}.

To satisfy the minimum feature-width manufacturing constraint, $\mathcal{L}$ is defined as the relative area of features thinner than $w_\text{min}$. These areas are identified by first eroding the solid regions using convolution with a circular kernel of diameter $w_\text{min}$ and then expanding the result using the same kernel. Regions that are too thin disappear during the erosion and are therefore not recovered by the subsequent expansion, while sufficiently wide regions remain unchanged. The same procedure is applied to the void regions, so that both invalid solid and void areas contribute to the penalty function $\mathcal{L}$. This process is also illustrated in Figure~\ref{fig:freeform-scheme}.

A key challenge in the freeform parametrization is the soft binarization. The lens topology $\boldsymbol{\rho}$ should ideally contain only values of 0 and 1, but direct binarization using a hard threshold produces a piecewise-constant function and therefore zero gradients almost everywhere. A common way to obtain a continuous parametrization is to use a sigmoid or similar function: $\rho_{ij} = \sigma(\beta \bar{x}_{ij})$, where $\beta$ controls the binarization strength. Typically, $\beta$ is initially kept relatively low and gradually increased during optimization to make $\boldsymbol{\rho}$ increasingly binary~\cite{Hammond2021-constrained-design}. While effective, this approach has two drawbacks in the context of surrogate-based optimization. First, the schedule for $\beta$ has to be chosen carefully: increasing it too quickly can prevent the geometry from changing, whereas increasing it too slowly can drive the geometric parameters toward values close to zero, resulting in a substantially non-binary $\boldsymbol{\rho}$. Second, during the early stages of optimization, the permittivity distribution contains smooth transitions throughout the lens rather than only at material boundaries. Consequently, a surrogate model must be trained not only on actual lens geometries but also on such intermediate structures, increasing the size and computational cost of the training dataset.

We therefore use an alternative soft binarization in which intermediate values $0 < \rho_{ij} < 1$ occur only at the boundaries between solid and void regions. We consider $\bar{x}_{ij}$ to be samples of a smooth two-dimensional function $f$ at the vertices of a regular grid. Within each grid cell, $f$ is approximated by a tangent plane, and $\rho_{ij}$ is interpreted as the relative area of the cell occupied by the solid material. Under this approximation, the signs of the four corner values
\begin{equation*}
    C_{ij} =
    \left\{
    \bar{x}_{ij},
    \bar{x}_{i+1,j},
    \bar{x}_{i,j+1},
    \bar{x}_{i+1,j+1}
    \right\}
\end{equation*}
determine whether the cell is fully filled, empty, or intersected by the solid-void boundary. If all four corner values are positive, the cell is fully filled and $\rho_{ij}=1$. If all four are negative, the cell is empty and $\rho_{ij}=0$. Intermediate values occur when the signs of the corner values differ, in which case the tangential plane intersects the cell. The exact filling fraction can in principle be obtained from this intersection, but its general expression is complex. We instead use the following simple approximation:
\begin{equation*}
    \rho_{ij} =
    \frac{\max(C_{ij})}
    {\max(C_{ij})-\min(C_{ij})}
\end{equation*}

With this parametrization in place, we were able to train a surrogate neural network. However, an MLP is no longer a suitable architectural choice, since the freeform topology contains thousands of input parameters. In this work, we used a $100\times100$ parameter matrix, giving a total of $10^4$ input parameters. Since consecutive MLP layers are fully connected, their parameter count grows rapidly with the input dimension, leading to high memory requirements and severe overfitting. Among neural network architectures suitable for predicting solutions of parametric PDEs, the Fourier neural operator (FNO) is a particularly suitable choice \cite{Li2021-fno}. Similar to an MLP, it consists of a sequence of feed-forward layers, but each layer combines two operations. The first is a point-wise linear transformation of the input feature maps, equivalent to a $1\times1$ convolution, while the second operation transforms the Fourier modes independently using a separate learned matrix for each retained mode. High-frequency modes are discarded, limiting the number of trainable parameters. The two outputs are then added and passed through a nonlinear activation function.

In our implementation, the FNO takes the lens topology matrix $\boldsymbol{\rho}$ as input and outputs a set of images representing the real and imaginary parts of the transmitted and reflected lateral electric field components. The Fourier amplitudes $\hat{\vb{E}}$ are then obtained using FFT, followed by the same power normalization as described above.

Again, the training data were generated by simulating electromagnetic fields scattered by random lenses. However, if parameter matrices $\vb{x}$ were generated completely at random from a uniform distribution, the resulting lenses would not satisfy the manufacturing constraints. At the same time, during the optimization process, the lens topologies are gradually pushed towards a prescribed minimum feature size $w_\text{min}$. To make the training dataset representative of the topologies encountered during optimization, we first generated $\vb{x}$ from a uniform distribution and then performed a few steps of gradient descent minimizing $\mathcal{L}$, with $w_\text{min}$ fixed for each sample. Since $\mathcal{L}$ only measures the violation of the manufacturing constraints, this procedure does not require electromagnetic simulations and is computationally inexpensive. Different training samples were generated with different values of $w_\text{min}$, covering a range from very small values, corresponding to the beginning of optimization, to substantially larger values, corresponding to later stages. The final dataset contained 32768 training samples and 128 validation samples. After training several FNO models using backpropagation and performing empirical model selection, we chose a model with 7 hidden layers, 64 channels in each layer, 16 Fourier modes retained in each image direction, and GELU activation. The FNO architecture and training details are presented in Section~S2.

\begin{figure}[htb]
    \def\imgw{1.5cm}
    \centering

    \bgroup
    \renewcommand{\arraystretch}{1.5}
    \setlength{\tabcolsep}{3pt}
    \begin{tabular}{ccccc}
        Lens & True field & Predicted & Error\\
        \includegraphics[width=\imgw,valign=c]{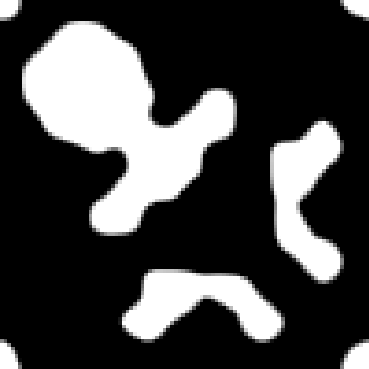} & \includegraphics[width=\imgw,valign=c]{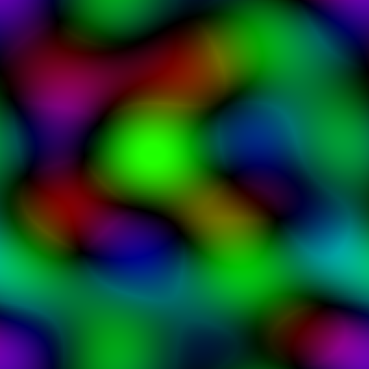} & \includegraphics[width=\imgw,valign=c]{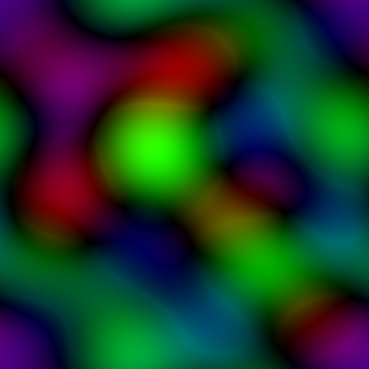} & \includegraphics[width=\imgw,valign=c]{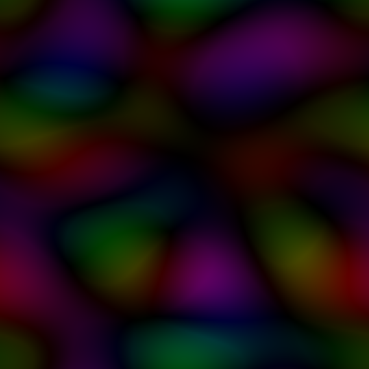} \\
        \\[-0.4cm]
        \includegraphics[width=\imgw,valign=c]{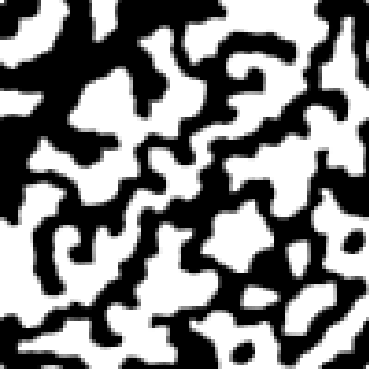} & \includegraphics[width=\imgw,valign=c]{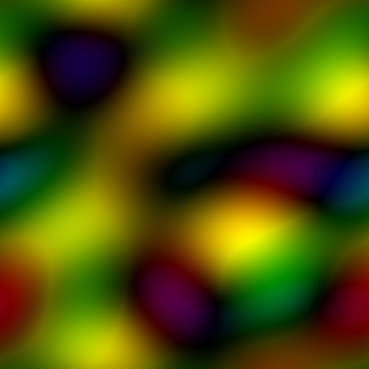} & \includegraphics[width=\imgw,valign=c]{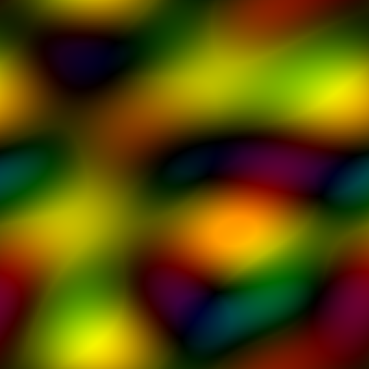} & \includegraphics[width=\imgw,valign=c]{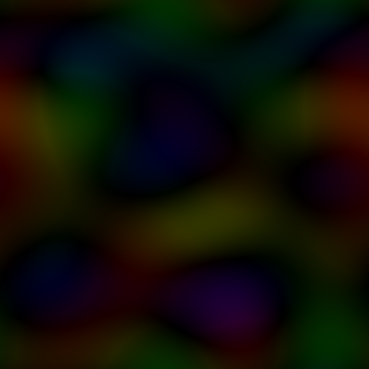}
    \end{tabular}
    \egroup
    \caption{Comparison of the FMM-simulated and FNO-predicted electric fields for two validation samples at the red wavelength. The same HSV visualization and normalization as in Figure~\ref{fig:mlp_validation} are used.}
    \label{fig:fno_validation}
\end{figure}

The results of the training are shown in Figure~\ref{fig:fno_validation}. The field prediction error is substantially larger than in the low-parametric case, but the model is still capable of capturing overall scattering properties quite well. Importantly, a single $\nabla u$ evaluation by the FNO surrogate model takes on average $5.4 \cdot 10^{-3}$~s, making it 250 times faster than a rigorous FMM simulation.

\begin{figure}[htb]
    \centering
    \begin{tikzpicture}
    \begin{axis}[
        width=\linewidth,
        height=0.7\linewidth,
        xlabel={Optimization Step},
        ylabel={Objective function $u$},
        align=center,
        legend style={font=\footnotesize},
        legend pos=north west,
        legend style={cells={align=left}},
        legend cell align={left},
        grid=major,
        ymin=-0.2, ymax=1.,
        xmin=0, xmax=160,
        every axis plot/.append style={
            mark=none,
            line width=2pt,
        },
    ]

    \pgfplotstableread{
        step preopt rng0 rng1 rng2
        0	0.5523711	0.18325436	0.19072837	0.1382314
        1	0.5661885	0.1949861	0.1583682	0.13941872
        2	0.5718524	0.19362038	0.16738507	0.14557135
        3	0.57805634	0.1889888	0.19744462	0.1507091
        4	0.5812571	0.18539906	0.21737778	0.13081783
        5	0.58369035	0.19034678	0.21714991	0.12872577
        6	0.58633596	0.1927757	0.22323972	0.12024677
        7	0.5889954	0.1966427	0.23452029	0.1324018
        8	0.592444	0.1982215	0.22840485	0.15987644
        9	0.59641474	0.19790858	0.2425319	0.17556381
        10	0.5998881	0.21517369	0.254655	0.18030417
        11	0.60090655	0.2332811	0.2670284	0.18761152
        12	0.59845436	0.25834033	0.2736673	0.19850895
        13	0.6030505	0.2829809	0.28972495	0.21594667
        14	0.6034026	0.3046096	0.3050588	0.20650372
        15	0.60541856	0.31636405	0.30981645	0.23710379
        16	0.60845464	0.32719693	0.30603135	0.25568813
        17	0.61154985	0.3318294	0.3131582	0.27594662
        18	0.6135042	0.34067023	0.3218606	0.30591163
        19	0.61257625	0.3458117	0.33194157	0.29569432
        20	0.6172538	0.35664544	0.33394808	0.31275675
        21	0.61696005	0.36300775	0.34101427	0.31821883
        22	0.6179934	0.37531054	0.34964126	0.33218384
        23	0.6176487	0.38180798	0.35334438	0.3483393
        24	0.6191911	0.38840815	0.3625421	0.361706
        25	0.619953	0.39356717	0.3679138	0.37400636
        26	0.6213311	0.38775605	0.36792573	0.3719984
        27	0.62319446	0.38302267	0.3765434	0.36773893
        28	0.6240883	0.38646162	0.35476565	0.36576325
        29	0.62586355	0.39130628	0.34181315	0.35985586
        30	0.6256482	0.39040375	0.34292048	0.35245964
        31	0.62432265	0.39450675	0.3319068	0.35479748
        32	0.6261437	0.40339893	0.34448153	0.35285363
        33	0.62612045	0.41062638	0.35729992	0.35430536
        34	0.62350094	0.41905165	0.36515826	0.3637485
        35	0.62445927	0.42347324	0.3738076	0.374356
        36	0.62511706	0.42841953	0.3788762	0.37986064
        37	0.6295627	0.42890292	0.3808003	0.37557906
        38	0.6329579	0.43081397	0.38212717	0.37754425
        39	0.63073003	0.43445307	0.38698584	0.3742777
        40	0.6312294	0.43569505	0.3946479	0.37665114
        41	0.6355146	0.43890107	0.4006266	0.38075706
        42	0.6360208	0.4428107	0.404988	0.3803247
        43	0.6372966	0.3927498	0.40629488	0.38520825
        44	0.6389473	0.31759858	0.4100272	0.38558388
        45	0.64013743	0.29998076	0.40620145	0.38815174
        46	0.6411662	0.2991302	0.39578456	0.38978478
        47	0.64314103	0.3216736	0.39387286	0.39198458
        48	0.64168096	0.33521736	0.40074837	0.40737605
        49	0.64249355	0.33915013	0.4032966	0.404387
        50	0.6440765	0.34296772	0.39723498	0.40922853
        51	0.6443432	0.3081712	0.39108214	0.39610857
        52	0.643412	0.30533242	0.3934121	0.39975905
        53	0.644207	0.3031186	0.3907002	0.40587324
        54	0.6454943	0.3152033	0.39695024	0.41199684
        55	0.6442328	0.35082036	0.37398016	0.40827656
        56	0.6474073	0.38444102	0.37121135	0.41268894
        57	0.6466589	0.397326	0.37626132	0.3760214
        58	0.649001	0.39643615	0.37537324	0.3331002
        59	0.6413672	0.39169595	0.38262832	0.3200243
        60	0.6397225	0.3829074	0.37727246	0.25333044
        61	0.63574785	0.38568115	0.3813362	0.23755205
        62	0.6374836	0.39480156	0.38008425	0.22755337
        63	0.64655405	0.40412602	0.38117695	0.21373236
        64	0.6487651	0.40953442	0.3812266	0.21845162
        65	0.6447125	0.40299505	0.37398872	0.21553457
        66	0.6452906	0.41181064	0.37123343	0.22483394
        67	0.6457974	0.41072702	0.360524	0.23913181
        68	0.63967156	0.40217322	0.3307315	0.26319286
        69	0.6469158	0.3937975	0.34805173	0.2720748
        70	0.647905	0.3985318	0.34266478	0.27767974
        71	0.64150214	0.362203	0.33871996	0.27907032
        72	0.63035566	0.36438844	0.34049186	0.28231952
        73	0.6308089	0.36842287	0.33767653	0.2889533
        74	0.6332274	0.38336703	0.32928014	0.3059001
        75	0.63673043	0.39975446	0.337542	0.33167276
        76	0.63600993	0.4123754	0.31418616	0.3331138
        77	0.63615304	0.41246456	0.31010255	0.3280489
        78	0.641424	0.41705328	0.32225174	0.3312328
        79	0.64048517	0.40965062	0.32689458	0.3381438
        80	0.6445114	0.41259	0.32024288	0.32857835
        81	0.639389	0.4169869	0.32821712	0.32858545
        82	0.6350479	0.4068645	0.34198007	0.33065832
        83	0.6361977	0.40488464	0.35431784	0.28096312
        84	0.6381773	0.37681365	0.35736486	0.24417597
        85	0.6465391	0.37900966	0.36396724	0.234301
        86	0.6446874	0.37395972	0.3627033	0.2372604
        87	0.6454626	0.37807566	0.35934532	0.22441405
        88	0.647471	0.36679932	0.37043637	0.112576306
        89	0.64418817	0.36642563	0.3722832	0.101423115
        90	0.63938725	0.3580075	0.36661202	0.038112223
        91	0.6406672	0.37252912	0.37681472	0.005124271
        92	0.6424253	0.38583046	0.3777687	0.028469533
        93	0.6395658	0.38847455	0.3771926	0.05162096
        94	0.64513266	0.38105685	0.37967986	0.054686993
        95	0.6386734	0.3939062	0.3868416	0.046123207
        96	0.6446513	0.40920997	0.34052703	0.061655223
        97	0.6461625	0.40540597	0.34755215	0.011457205
        98	0.64141595	0.41879535	0.3341475	0.057226896
        99	0.6408515	0.41252968	0.3336538	0.10121223
        100	0.64007103	0.40914947	0.3335261	0.10125962
        101	0.6425619	0.4153535	0.3300068	0.11790925
        102	0.6454334	0.42352688	0.32309878	0.15359476
        103	0.64292806	0.41487786	0.3185432	0.12425339
        104	0.6471852	0.4028166	0.33381057	0.116657674
        105	0.6454189	0.4076928	0.35880935	0.046690553
        106	0.64530545	0.39283773	0.35558164	0.020298094
        107	0.647889	0.40326875	0.34744367	-0.10650772
        108	0.6464607	0.3856116	0.3575109	-0.099080384
        109	0.6366184	0.38748902	0.36809433	-0.20001093
        110	0.637965	0.38380095	0.37580365	-0.17638019
        111	0.6402534	0.4077086	0.37790316	-0.14910737
        112	0.6414931	0.4056481	0.37713188	-0.082430124
        113	0.64353526	0.41137338	0.3843586	-0.056563318
        114	0.6433492	0.41930127	0.38663232	-0.03406
        115	0.62262636	0.4254681	0.37480974	-0.011996299
        116	0.6371772	0.42462215	0.38218117	0.016064525
        117	0.6429049	0.42956728	0.37167642	0.054583758
        118	0.645585	0.43741262	0.3868342	0.08229542
        119	0.6482975	0.43952703	0.3860111	0.08784804
        120	0.6488363	0.44568133	0.3924483	0.111003846
        121	0.64965856	0.44240093	0.39727014	0.107302755
        122	0.64342135	0.45671976	0.39596996	0.11901492
        123	0.64230293	0.45213634	0.34552822	0.10565892
        124	0.64016557	0.45733076	0.3441852	0.13253528
        125	0.634332	0.46598238	0.3383505	0.1673015
        126	0.6353565	0.46642613	0.3537544	0.13960633
        127	0.63816047	0.4558607	0.35380006	0.14973181
        128	0.6461702	0.44580936	0.36994737	0.16229334
        129	0.64291847	0.43901455	0.38846144	0.15670821
        130	0.6437792	0.43508464	0.40462506	0.14374721
        131	0.64532846	0.44052517	0.38843703	0.14687407
        132	0.64467347	0.44273645	0.3842884	0.15059572
        133	0.6460093	0.4258177	0.3861003	0.15549088
        134	0.6369162	0.43664402	0.3942201	0.14349541
        135	0.6407747	0.43982744	0.38043422	0.15291208
        136	0.6387095	0.42463386	0.38311923	0.15674537
        137	0.6402053	0.42675745	0.37505794	0.15421578
        138	0.6444919	0.40959042	0.34778553	0.15829349
        139	0.6535125	0.42186052	0.3064227	0.14096022
        140	0.64844835	0.4283548	0.3084361	0.13885003
        141	0.65260816	0.43580973	0.29778576	0.13836825
        142	0.6541692	0.43650818	0.32991582	0.13292849
        143	0.6526699	0.41794378	0.34887433	0.1429953
        144	0.64770716	0.42696935	0.35098943	0.14765725
        145	0.65652746	0.42806435	0.3501513	0.13768455
        146	0.6554831	0.42011142	0.35669482	0.13686323
        147	0.65613633	0.4300093	0.3638557	0.13605398
        148	0.64956987	0.43602037	0.35987973	0.12720829
        149	0.64604175	0.44116563	0.3626511	0.12668008
        150	0.6357287	0.43816566	0.35418284	0.124773234
        151	0.63753355	0.44237906	0.36026162	0.13135743
        152	0.63814366	0.43133622	0.34151253	0.14933628
        153	0.6432788	0.4281144	0.3389711	-0.015823841
        154	0.64923143	0.4202639	0.2712308	-0.011082768
        155	0.6504321	0.42541444	0.25442705	0.021187961
        156	0.64699244	0.4279685	0.22957548	0.04131651
        157	0.64912975	0.42480648	0.21074021	0.037368983
        158	0.6475033	0.42903364	0.22858489	0.01772523
        159	0.65446377	0.41951418	0.2352798	0.040884882
        160	0.654032	0.40459323	0.28510112	0.050909758
    }\datatable
        
    \addplot[color=gray] table[x=step, y=rng0] {\datatable};

    \addplot[color=BurntOrange] table[x=step, y=preopt] {\datatable};

    \addplot[color=gray] table[x=step, y=rng1] {\datatable};

    \addplot[color=gray] table[x=step, y=rng2] {\datatable};

    \legend{Random initializations, Globally pre-optimized}

    \end{axis}
\end{tikzpicture}
    \vspace{-0.35cm}
    \caption{Convergence of rigorous gradient ascent for the freeform lens, comparing random and surrogate-optimized initializations. The former converge to different local maxima, while the latter reaches a substantially higher objective value much faster.}
    \label{fig:freeform-optimization}
\end{figure}
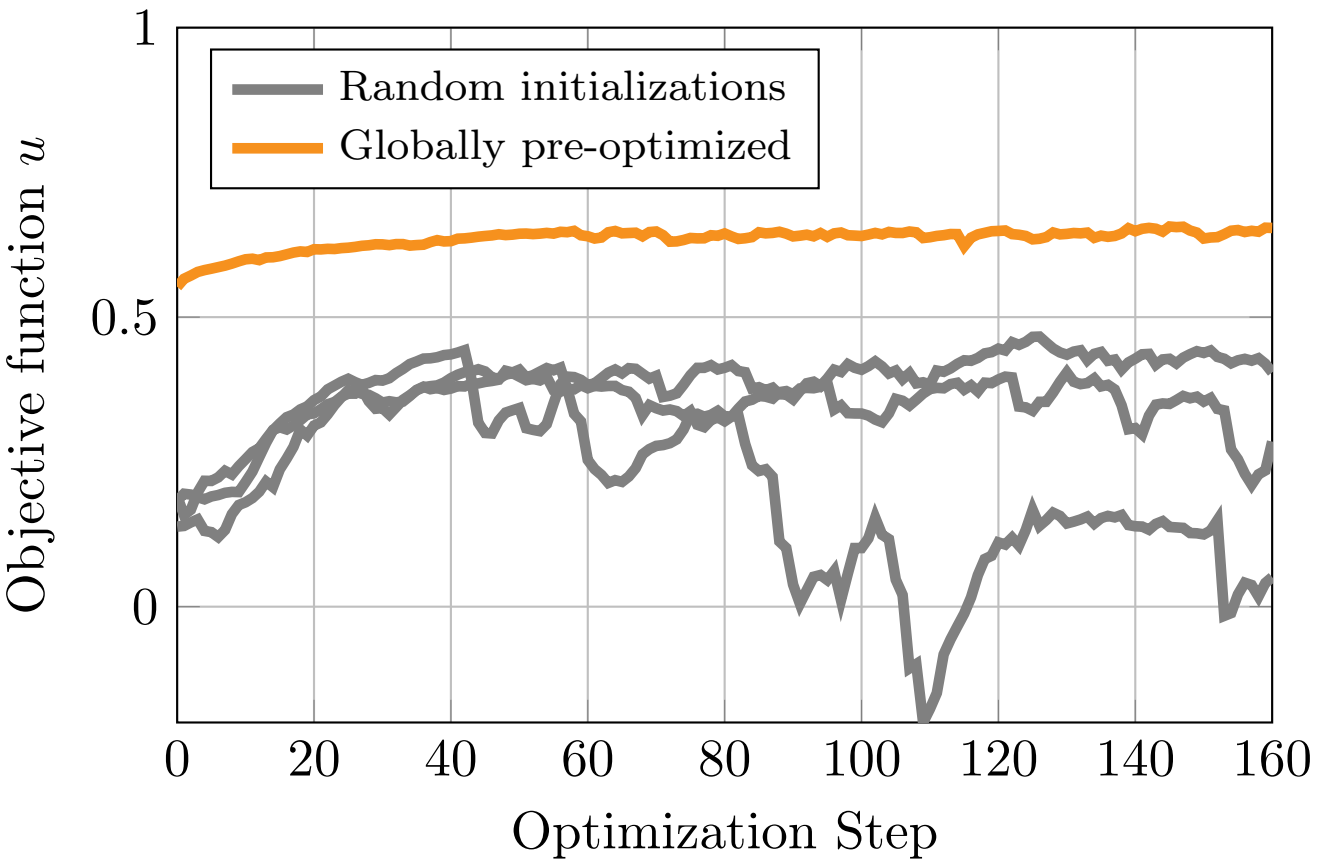

With the fast surrogate model trained, we performed the same random-restart gradient ascent optimization as before, but increased both the number of ascent steps and the number of restarts to 500 due to the increased problem complexity. Unlike in the low-parametric case, where the surrogate was sufficiently accurate to reliably identify the best solution, the larger prediction error of the FNO makes the ranking of the best solutions less reliable. We therefore selected the top 5 solutions according to the FNO surrogate and used them as initializations for local rigorous optimization, from which the best solution was selected. The convergence of gradient ascent from random and surrogate-based initializations is shown in Figure~\ref{fig:freeform-optimization}. Although the surrogate-preoptimized solutions do not converge as quickly as in the low-parametric case, they still reach substantially higher objective-function values than random initializations.

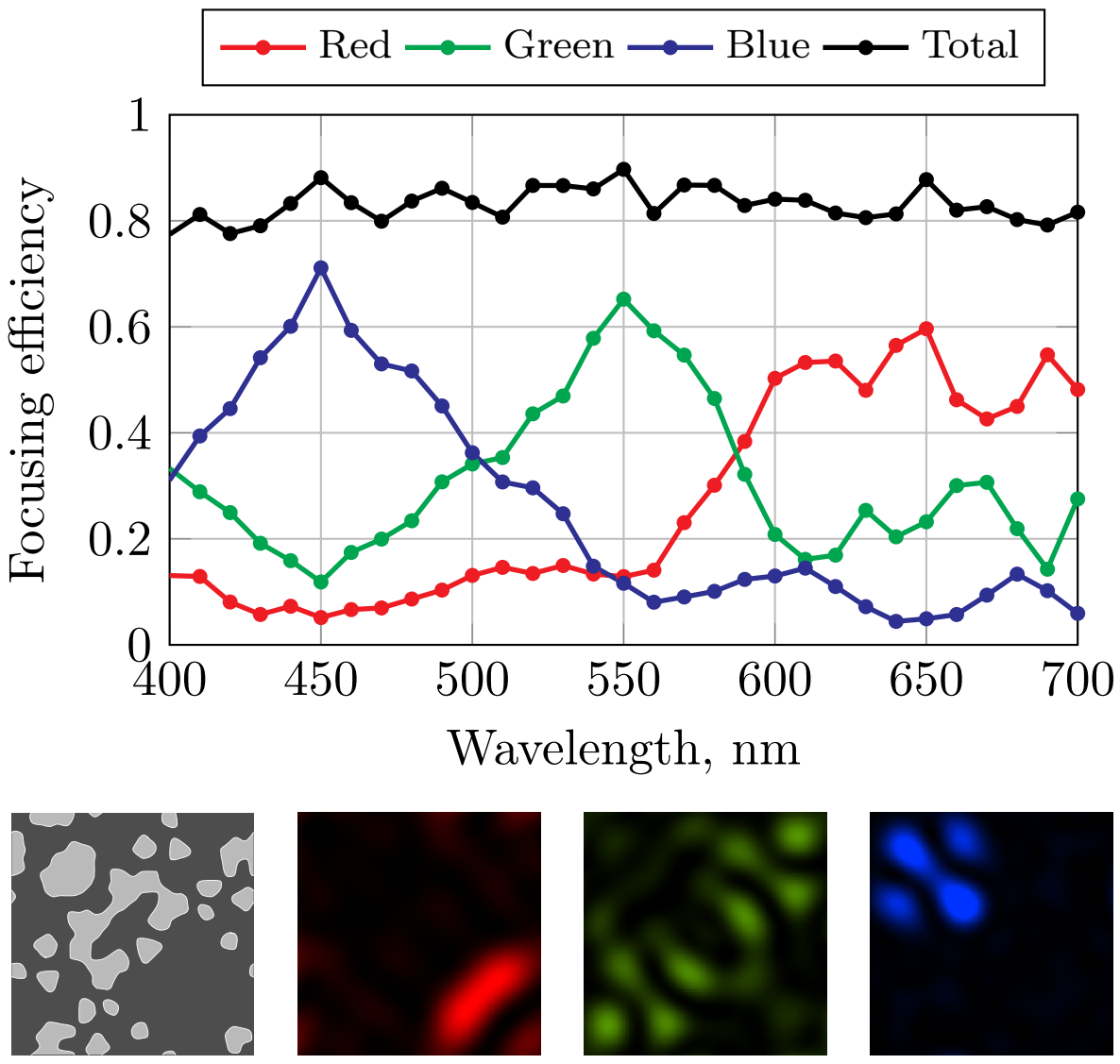
\begin{figure}[H]
    \centering
    \begin{tikzpicture}
\begin{axis}[
    width=0.9\linewidth,
    height=0.6\linewidth,
    xlabel={Wavelength, nm},
    ylabel={Focusing efficiency},
    align=center,
    legend style={font=\footnotesize},
    legend style={
        at={(0.5, 1.2)},
        anchor=north,
        cells={align=left}
    },
    legend columns = 4,
    legend cell align={left},
    grid=major,
    ymin=0., ymax=1.,
    xmin=400, xmax=700,
    every axis plot/.append style={
        mark=*,
        line width=1pt,
        mark options={scale=0.5},
    },
]

\pgfplotstableread{
    wl	r	g	b	total
    399.99	0.13075681	0.33294747	0.3105893	0.77429358
    410	0.12900697	0.28880242	0.39406666	0.81187605
    420	0.080795474	0.249461894	0.44564968	0.775907048
    430	0.057314157	0.191600816	0.54169106	0.790606033
    440	0.07281709	0.158834416	0.6009544	0.832605906
    450	0.051505953	0.118580817	0.71121156	0.88129833
    460	0.06651954	0.17434212	0.5933256	0.83418726
    470	0.069634005	0.19954295	0.53004766	0.799224615
    480	0.086443126	0.234071656	0.5166955	0.837210282
    490	0.1032967	0.30747848	0.45061746	0.86139264
    500.01	0.13097818	0.34120272	0.3624187	0.8345996
    510	0.14622329	0.35335398	0.30731905	0.80689632
    520	0.13463753	0.43583498	0.29621047	0.86668298
    530	0.14968523	0.46952379	0.24730785	0.86651687
    540	0.1335778	0.57829952	0.14829615	0.86017347
    550	0.12875518	0.65214405	0.11619714	0.89709637
    560	0.14084959	0.59252624	0.080464415	0.813840245
    570	0.23051462	0.54660993	0.090356216	0.867480766
    580	0.30109888	0.46480268	0.100934565	0.866836125
    590	0.38368976	0.32166108	0.12347017	0.82882101
    600	0.5027566	0.20824624	0.1298552	0.84085804
    610	0.5326509	0.16125997	0.14477047	0.83868134
    620	0.5354006	0.169238866	0.110008806	0.814648272
    630	0.48019454	0.25369139	0.07202444	0.80591037
    640	0.5649226	0.203818335	0.04422711	0.812968045
    650	0.5963503	0.232159094	0.049180534	0.877689928
    660	0.46237046	0.30046408	0.057236314	0.820070854
    670	0.4261538	0.30665294	0.09378867	0.82659541
    680	0.449772	0.21913984	0.1333766	0.80228844
    690	0.5471399	0.14269669	0.10214867	0.79198526
    700	0.48164403	0.27525207	0.059359483	0.816255583
}\datatable

\addplot[color=Red] table[x=wl, y=r] {\datatable};
\addplot[color=Green] table[x=wl, y=g] {\datatable};
\addplot[color=Blue] table[x=wl, y=b] {\datatable};
\addplot[color=black] table[x=wl, y=total] {\datatable};

\legend{Red, Green, Blue, Total}

\end{axis}
\end{tikzpicture}
    \begin{tikzpicture}
        \node {
            \includegraphics[width=1.7cm]{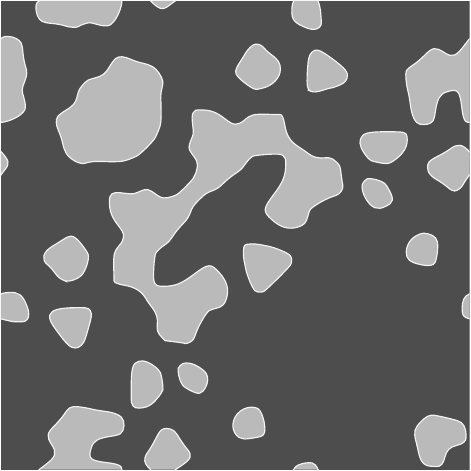}
            \hspace{2pt}
            \includegraphics[width=1.7cm]{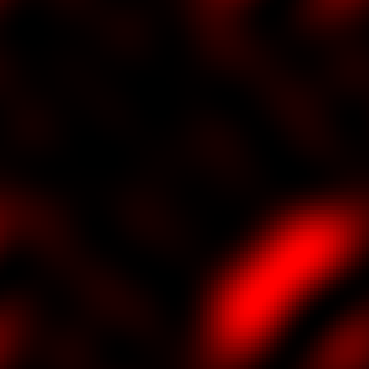}
            \hspace{2pt}
            \includegraphics[width=1.7cm]{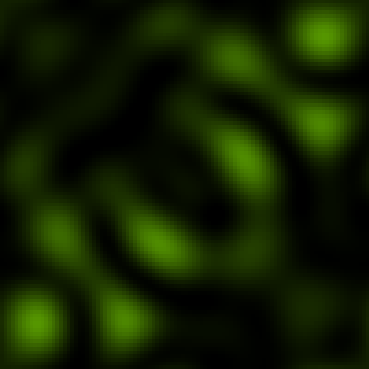}
            \hspace{2pt}
            \includegraphics[width=1.7cm]{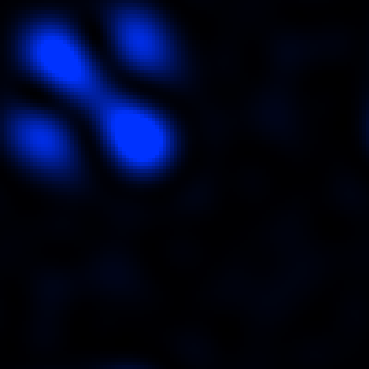}
        };
    \end{tikzpicture}
    \caption{Final freeform lens design (bottom left) and its spectral performance. The top plot shows the relative power focused onto the RGB photodetectors (the two green detectors are combined) and the total transmitted power as functions of wavelength. Bottom: field intensity at the detector plane for the RGB wavelengths.}
    \label{fig:freeform-spectrum}
\end{figure}

Figure~\ref{fig:freeform-spectrum} demonstrates the final freeform lens design and its spectral performance, evaluated by the FMM. The average efficiency is $\eta_\text{rgb} = 0.65$, with the minimum feature width of 73 nm.

\section{Discussion and Conclusion}
This work demonstrates a surrogate-assisted inverse-design approach that combines rigorous differentiable electromagnetic simulation with deep neural-network models. Compared with rigorous electromagnetic simulations, surrogate models offer two important advantages: much faster field evaluation and direct differentiability, enabling efficient gradient-based optimization. At the same time, they introduce additional costs and limitations associated with training, prediction accuracy, and generalization. In this section, we discuss these aspects and assess the practical benefit of the proposed approach for Bayer color-sorting metalenses.

An important question is whether the computational cost of generating the training data is justified by the faster surrogate evaluations. In the low-parametric case, the MLP was trained and validated on a total of 8320 samples, each requiring one rigorous FMM simulation without gradient evaluation. Training the MLP itself was much less expensive than generating this dataset. The trained surrogate was then used for 100 random-restart optimizations with 100 gradient-ascent steps each, resulting in 10000 evaluations of $\nabla u$. Thus, the number of surrogate gradient evaluations was larger than the number of rigorous simulations required to generate the training data. In addition, a rigorous gradient evaluation is more expensive than a forward FMM simulation. The computational advantage therefore already appears even in the relatively simple low-parametric proof-of-concept example.

When compared with gradient-free optimization, the deep learning surrogate does not give a clear advantage. For example, the genetic algorithm used in~\cite{Hsu2025-bayer-sorter} had a population size of 80 and 20 generations, requiring only 1600 objective-function evaluations, which is smaller than the 8320 samples used to train and validate our MLP. Gradient-free methods can indeed be more efficient than gradient-based methods for low-parametric multimodal problems~\cite{mdobook}. However, the cost of training the surrogate can be amortized when multiple optimization runs are needed. In this problem, for example, the gradient-ascent step size and the constraint weight $\gamma$ had to be fine-tuned, and different minimum pillar widths $w_\text{min}$ could also be considered. After the initial training, such additional optimizations require only inexpensive surrogate evaluations. Thus, while a gradient-free method may be preferable for a single low-parametric optimization, a deep learning surrogate can still be advantageous when the design process involves repeated optimization with different settings or constraints as it allows iterating designs quickly.

The benefit of the deep learning surrogates is much larger in the freeform case. The FNO training and validation datasets contained 32896 samples, while the surrogate-driven gradient ascent optimization involved 500 random restarts with 500 steps each, resulting in 250000 evaluations of $\nabla u$. This is the main advantage of the proposed approach: after an initial investment in training data, the surrogate can be used for a large number of inexpensive evaluations, making extensive global exploration of a high-dimensional design space possible. Such exploration would be prohibitively expensive if every evaluation required a rigorous electromagnetic simulation.

The main limitation of the surrogate models presented here is that they are trained for fixed system parameters. In our implementation, the wavelength, lens period, substrate, lens feature thickness, and angle of incidence are not inputs to the neural networks and therefore have to remain fixed. A separate model is needed when these parameters are changed. This is particularly relevant for broadband or angle-tolerant devices. In the present Bayer-sorter problem, three models were required for the three RGB wavelengths. As shown in Section~S4, both optimized designs are also highly sensitive to the angle of incidence, with the focusing efficiency dropping to approximately the color-filter level at an incidence angle of only $5^\circ$. Achieving better angular tolerance would require including nonzero incidence angles in the optimization, which in turn would require additional models and training data. More generally, however, the same issue also increases the cost of fully rigorous optimization, since each additional wavelength or angle requires additional rigorous simulations during every objective-function evaluation. The surrogate approach therefore still offers a computational advantage, even when multiple operating conditions are considered.

A possible direction for future work is to develop more general surrogate models that take system parameters as additional inputs. Such a model could be reused across a wider range of designs and operating conditions. At the same time, this would require more training data and a different network architecture, so developing such a model is beyond the scope of the present work. The present results show that even single-use surrogates with fixed system parameters can already provide a computational advantage, especially in the freeform case.

Another limitation is the prediction error of the surrogate models. The FNO, in particular, has a larger field prediction error than the MLP. We show, however, that the surrogate does not need to reproduce the rigorous solver perfectly to be useful: it only needs to provide sufficiently accurate gradients and identify promising regions of the design space. The final design can then be optimized using the rigorous differentiable solver. Our results show that MLP and FNO architectures can provide a useful balance between prediction accuracy and computational cost.

Although the method was demonstrated for a Bayer color sorter, the underlying approach is not specific to this application. The neural networks are trained to predict the scattered electromagnetic field of the lens, while the focusing-efficiency objective is applied during the optimization only. The same framework could therefore be considered for other photonic inverse-design problems involving similar dielectric metasurfaces.

Overall, the results establish surrogate-assisted inverse design as a viable strategy for photonic device optimization. The MLP provides a 5000-fold speedup in gradient evaluation, although its training cost is justified mainly when the model is reused for multiple optimization runs with different settings or constraints. The FNO provides a 250-fold speedup and, in the freeform case, makes extensive topology exploration practical: the training data can be generated in advance, and the trained model can then be used for hundreds of thousands of inexpensive gradient evaluations. This makes it possible to train a surrogate overnight and complete the subsequent design optimization in tens of minutes. Finally, the resulting Bayer color sorter achieves a focusing efficiency of 65\% under normal incidence, illustrating the potential of the proposed approach for designing high-efficiency photonic devices.

\section*{Data availability}
The code developed in this work is publicly available at \texttt{https://github.com/levdik/fmmeta}.

\bibliographystyle{unsrt}
\bibliography{fno-bayer-sorter}

\newpage

\onecolumn
\setcounter{figure}{0}
\renewcommand{\thefigure}{S\arabic{figure}}
\setcounter{table}{0}
\renewcommand{\thetable}{S\arabic{table}}

\begin{center}
    \section*{Supporting Information}
\end{center}

\vspace{1cm}

\section*{S1 MLP Architecture and Training}
MLPs used in this work are standard deep feedforward neural networks with fully connected layers. They have 3 input neurons representing $x_\text{r}, x_\text{g}, x_\text{b}$ and 6 hidden layers with 256 neurons each. GELU activation function is used after each of the layers except for the last one (since field amplitudes can be negative). During training the output neurons are directly interpreted as real and imaginary parts of transmitted and reflected $\hat{\vb{E}}_\parallel$. During inference the output neuron activations are further normalized by power. The architecture of all three (red, green and blue) FNNs are identical, the only difference is the number of output neurons, since the number of propagating waves depends on the wavelength.

With normal incidence and metalens period $L$ = 2~$\upmu$m, red light with $\lambda_\text{r}$ = 650~nm has $N_\text{r}$ = 29 propagating waves, green light with $\lambda_\text{g}$ = 550~nm has $N_\text{g}$ = 45 and blue light with $\lambda_\text{b}$ = 450~nm has $N_\text{b}$ = 61. MLP output has $8N$ neurons: real and imaginary parts of transmitted and reflected $\hat{E}_x$ and $\hat{E}_y$.

The MLP was trained with backpropagation, MSE loss, Adam optimizer with $5 \cdot 10^{-4}$ learning rate, batch size of 32. Training and validation losses for all three RGB models are shown in Figure~\ref{si-fig:mlp-learning-curves}.

\begin{figure}[htb]
    \centering
    \input{mlp-learning-curves}
    \caption{MLP Learning curves.}
    \label{si-fig:mlp-learning-curves}
\end{figure}

Learning curves clearly show overfitting, models were regularized by early stopping, i.e. the final model is the one with minimal validation loss.

\newpage

\section*{S2 FNO Architecture and Training}
\begin{figure}[htb]
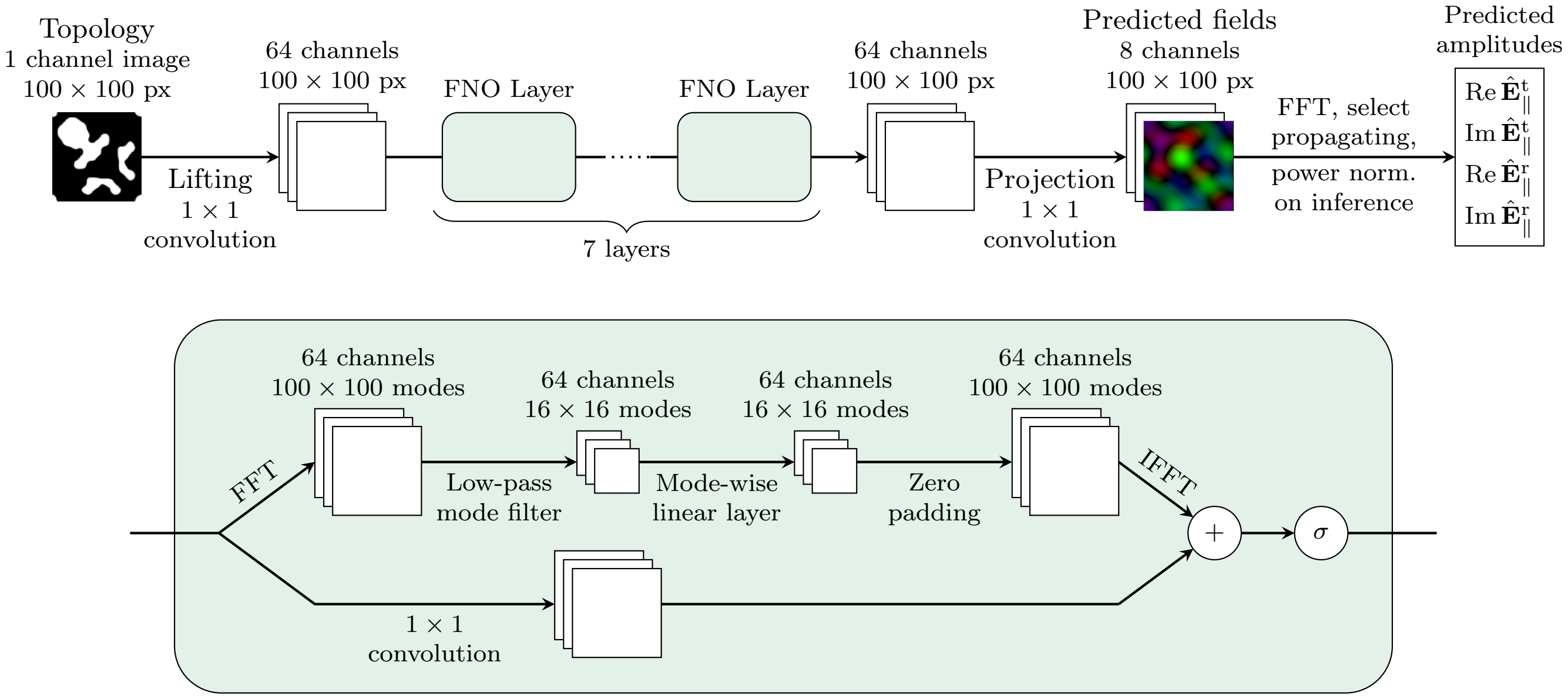

    \centering
    \begin{tikzpicture}[
        every node/.style={align=center, font=\footnotesize},
    ]
        \def\bw{1}
        \def\bsep{2.65}
        \def\r{0.3}
        \def\d{0.1}
        
        \node[inner sep=0, outer sep=0] at (0, 0) (lens) {\includegraphics[width=\bw cm]{freeform_validation_pattern_1.png}};
        \node[above] at (lens.north) {\small Topology\\1 channel image\\$100 \times 100$ px};
        
        \draw[fill=white] (\bsep-\bw/2-\d, -\bw/2+\d) rectangle ++ (\bw, \bw);
        \draw[fill=white] (\bsep-\bw/2, -\bw/2) rectangle ++ (\bw, \bw);
        \draw[fill=white] (\bsep-\bw/2+\d, -\bw/2-\d) rectangle ++ (\bw, \bw);
        \node[above] at (\bsep, \bw/2 + \d) {64 channels\\$100 \times 100$ px};
        
        \draw[thick, ->] (lens.east) -- (\bsep-\bw/2-\d, 0) node[midway, below] {\small Lifting\\$1 \times 1$\\convolution};
        \draw[thick] (\bsep+\bw/2+\d, 0) -- ({(1.75+0.4)*\bsep}, 0);
        \draw[thick, dotted] ({(1.75+0.4)*\bsep}, 0) -- ({(1.75+0.6)*\bsep}, 0);
        \draw[thick, ->] ({(1.75+0.6)*\bsep}, 0) -- (3.5*\bsep-\bw/2-\d, 0);

        \draw[rounded corners=5pt, fill=ForestGreen!10] (1.75*\bsep-1.5*\bw/2, -\bw/2) rectangle ++(1.5*\bw, \bw);
        \node[above] at (1.75*\bsep, \bw/2) {FNO Layer};
        \draw[rounded corners=5pt, fill=ForestGreen!10] (2.75*\bsep-1.5*\bw/2, -\bw/2) rectangle ++(1.5*\bw, \bw);
        \node[above] at (2.75*\bsep, \bw/2) {FNO Layer};

        \draw[decorate, decoration={brace, mirror, amplitude=7pt}] (1.75*\bsep-0.85*\bw, -0.6) -- (2.75*\bsep+0.85*\bw, -0.6) node[midway, below, yshift=-0.2cm] {7 layers};

        \draw[fill=white] (3.5*\bsep-\bw/2-\d, -\bw/2+\d) rectangle ++ (\bw, \bw);
        \draw[fill=white] (3.5*\bsep-\bw/2, -\bw/2) rectangle ++ (\bw, \bw);
        \draw[fill=white] (3.5*\bsep-\bw/2+\d, -\bw/2-\d) rectangle ++ (\bw, \bw);
        \node[above] at (3.5*\bsep, \bw/2 + \d) {64 channels\\$100 \times 100$ px};

        \draw[thick, ->] (3.5*\bsep+\bw/2+\d, 0) -- (4.6*\bsep-\bw/2-\d, 0) node[midway, below] {\small Projection\\$1 \times 1$\\convolution};
        \draw[fill=white] (4.6*\bsep-\bw/2-\d, -\bw/2+\d) rectangle ++ (\bw, \bw);
        \draw[fill=white] (4.6*\bsep-\bw/2, -\bw/2) rectangle ++ (\bw, \bw);
        \draw[fill=white] (4.6*\bsep-\bw/2+\d, -\bw/2-\d) rectangle ++ (\bw, \bw);
        \node[above] at (4.6*\bsep, \bw/2 + \d) {\small Predicted fields\\8 channels\\$100 \times 100$ px};
        \node at (4.6*\bsep+\d, -\d) {\includegraphics[width={\bw cm}]{freeform_validation_field_pred_1.png}};

        \draw[thick, ->] (4.6*\bsep+\bw/2+\d, 0) -- ++(2.5, 0) coordinate (z) node[midway, yshift=1pt] {FFT, select\\propagating,\\[2pt]power norm.\\on inference};
        
        \draw ($(z) + (0, -2*\bw/2)$) rectangle ++(\bw, 2*\bw);
        \node at ($(z) + (0.5*\bw, 0)$) {$\Re\hat{\vb{E}}^\text{t}_\parallel$\\$\Im\hat{\vb{E}}^\text{t}_\parallel$\\$\Re\hat{\vb{E}}^\text{r}_\parallel$\\$\Im\hat{\vb{E}}^\text{r}_\parallel$};
        \node[above] at ($(z) + (\bw/2, \bw)$) {Predicted\\amplitudes};
    \end{tikzpicture}

    \vspace{0.5 cm}
    
    \begin{tikzpicture}[
        every node/.style={align=center, font=\footnotesize},
    ]
        \def\bw{1}
        \def\bsep{2.7}
        \def\r{0.3}
        \def\d{0.1}

        \coordinate (a) at (0, 0);
        \draw[thick] (a) -- ++(-1, 0);
        \draw[thick, ->] (a) -- ++(0.4*\bsep, 0.8*\bw) coordinate (b1) node[midway,above,sloped] {FFT};
        \draw[fill=white] ($(b1) + (0, -\bw/2+\d)$) rectangle ++ (\bw, \bw);
        \draw[fill=white] ($(b1) + (\d, -\bw/2)$) rectangle ++ (\bw, \bw);
        \draw[fill=white] ($(b1) + (2*\d, -\bw/2-\d)$) rectangle ++ (\bw, \bw);
        \node[above] at ($(b1) + (\d+\bw/2, \d+\bw/2)$) {64 channels\\$100 \times 100$ modes};
        
        \draw[thick, ->] ($(b1) + (2*\d+\bw, 0)$) -- ++(\bsep-\bw/2-\bw/4-2*\d, 0) coordinate (c1) node[midway, below] {Low-pass\\mode filter};
        \draw[fill=white] ($(c1) + (0, -\bw/4+\d)$) rectangle ++ (\bw/2, \bw/2);
        \draw[fill=white] ($(c1) + (\d, -\bw/4)$) rectangle ++ (\bw/2, \bw/2);
        \draw[fill=white] ($(c1) + (2*\d, -\bw/4-\d)$) rectangle ++ (\bw/2, \bw/2);
        \node[above] at ($(c1) + (\d+\bw/4, \d+\bw/4)$) {64 channels\\$16 \times 16$ modes};

        \draw[thick, ->] ($(c1) + (2*\d+\bw/2, 0)$) -- ++(\bsep-\bw/2-\bw/4-2*\d, 0) coordinate (d1) node[midway, below] {Mode-wise\\linear layer};
        \draw[fill=white] ($(d1) + (0, -\bw/4+\d)$) rectangle ++ (\bw/2, \bw/2);
        \draw[fill=white] ($(d1) + (\d, -\bw/4)$) rectangle ++ (\bw/2, \bw/2);
        \draw[fill=white] ($(d1) + (2*\d, -\bw/4-\d)$) rectangle ++ (\bw/2, \bw/2);
        \node[above] at ($(d1) + (\d+\bw/4, \d+\bw/4)$) {64 channels\\$16 \times 16$ modes};

        \draw[thick, ->] ($(d1) + (2*\d+\bw/2, 0)$) -- ++(\bsep-\bw/2-\bw/4-2*\d, 0) coordinate (e1) node[midway, below] {Zero\\padding};
        \draw[fill=white] ($(e1) + (0, -\bw/2+\d)$) rectangle ++ (\bw, \bw);
        \draw[fill=white] ($(e1) + (\d, -\bw/2)$) rectangle ++ (\bw, \bw);
        \draw[fill=white] ($(e1) + (2*\d, -\bw/2-\d)$) rectangle ++ (\bw, \bw);
        \node[above] at ($(e1) + (\d+\bw/2, \d+\bw/2)$) {64 channels\\$100 \times 100$ modes};

        \coordinate (f1) at ($(e1) + (2*\d+\bw, 0)$);
        \coordinate (z) at ($(f1) + (0.4*\bsep, -0.8*\bw)$);
        \draw[thick, ->] (f1) -- ($(z)!\r cm!(f1)$) node[midway,above,sloped] {IFFT};

        \draw[thick, ->] (a) -- ++(0.4*\bsep, -0.8*\bw) -- ++(\bsep, 0) coordinate (c2) node[midway, below] {$1 \times 1$\\convolution};
        \draw[fill=white] ($(c2) + (0, -\bw/2+\d)$) rectangle ++ (\bw, \bw);
        \draw[fill=white] ($(c2) + (\d, -\bw/2)$) rectangle ++ (\bw, \bw);
        \draw[fill=white] ($(c2) + (2*\d, -\bw/2-\d)$) rectangle ++ (\bw, \bw);
        \draw[thick] ($(c2) + (2*\d+\bw, 0)$) -- ($(f1) - (0, 1.6*\bw)$) coordinate (f2);
        \draw[thick, ->] (f2) -- ($(z)!\r cm!(f2)$);

        \draw[fill=white] (z) circle (\r) node {$+$};
        \coordinate (y) at ($(z) + (4*\r, 0)$);
        \draw[thick, ->] ($(z)!\r cm!(y)$) -- ($(y)!\r cm!(z)$);
        \draw[fill=white] (y) circle (\r) node {$\sigma$};
        \draw[thick] ($(y) + (\r, 0)$) -- ++(1, 0);
        
        \begin{scope}[on background layer]
            \draw[rounded corners=15pt, fill=ForestGreen!10] ($(a) + (-0.5, -0.8*\bw-1)$) rectangle ($(y) + (\r+0.5, 0.8*\bw+1.6)$);
        \end{scope}
    \end{tikzpicture}
    \caption{FNO surrogate architecture.}
    \label{si-fig:fno-detaied-architecture}
\end{figure}

The architecture of the FNO used in this work is shown in Figure~\ref{si-fig:fno-detaied-architecture}.

The FNO was trained with backpropagation, MSE loss, Adam optimizer with $10^{-4}$ learning rate, batch size of 32. Training and validation losses for all three RGB models are shown in Figure~\ref{si-fig:fno-learning-curves}. Again, the models overfit, and the early stopping regularization was used.

\begin{figure}[htb]
    \centering
    \input{fno-learning-curves}
    \caption{FNO Learning curves.}
    \label{si-fig:fno-learning-curves}
\end{figure}

\newpage

\section*{S3 Lens optimization parameters}

The low-parametric lens was optimized using gradient ascent with the Adam optimizer, a step size of $10^{-2}$, and constraint-loss coefficient $\gamma=0.1$. The final design has a minimum feature width of 214~nm, satisfying the prescribed $w_\text{min}$.

The freeform lens was optimized using gradient ascent with the Adam optimizer and an exponential penalty, with the objective function
\begin{equation*}
    u = \eta_\text{rgb} + 1 - \exp(\gamma \mathcal{L})
\end{equation*}

The penalty parameter $\gamma$ was gradually increased to enforce the manufacturing constraints.

Surrogate pre-optimization consisted of 500 steps with a step size of $10^{-2}$. The penalty parameter $\gamma$ was increased linearly from 1 to 100 over the first 400 steps and then kept fixed. To ensure consistent objective evaluation, the best solution was selected only from the final 100 steps.

Rigorous refinement consisted of 160 steps with a step size of $7 \cdot 10^{-3}$, while $\gamma$ was increased linearly from 50 to 100.

The minimum feature width was set to $w_\text{min}=85$~nm. A limitation of the freeform parametrization is that the solid–void boundaries are defined only up to the pixel resolution. Since the width of a solid feature is determined by the positions of two boundaries, the resulting uncertainty in its width can be up to twice the pixel size. The unit cell is represented by a $100\times100$ pixel image, corresponding to a pixel size of 20~nm. This resolution is sufficient for accurate electromagnetic simulations, but the resulting uncertainty is relatively large for evaluating manufacturing constraints.

To reduce this uncertainty, the unit-cell image was upscaled to $300\times300$ pixels using Fourier interpolation when evaluating $\mathcal{L}$, reducing the pixel size to approximately 6.7~nm. The electromagnetic simulations were still performed using the original $100\times100$ representation.

The final design has a minimum feature width of 73~nm, which is within the expected uncertainty of up to twice the original pixel size.

\newpage

\section*{S4 Design Robustness}
The tables below demonstrate the robustness of the final nanopillar-based and freeform lens designs.

Table~\ref{tab:robustness-thickness} shows how the focusing efficiency changes when the solid features are widened or narrowed to simulate potential fabrication errors. The nanopillar-based design demonstrates strong robustness to these variations. The freeform design is more sensitive to fabrication errors, but maintains high efficiency even under over- or underetching.

\begin{table}[htb]
    \centering
    \begin{minipage}{0.4\linewidth}
        \centering
        Nanopillars
        \medskip

        \begin{tabular}{|c|c|}
        \hline
        Manufacturing error & $\eta_{rgb}$ \\ \hline
        -5 nm & 44 \% \\ \hline
        0 nm & 45 \% \\ \hline
        +5 nm & 43 \% \\ \hline
    \end{tabular}
    \end{minipage}
    \begin{minipage}{0.4\linewidth}
        \centering
        Freeform
        \medskip

        \begin{tabular}{|c|c|}
        \hline
        Manufacturing error, nm & $\eta_{rgb}$ \\ \hline
        -5 nm & 57 \% \\ \hline
        0 nm & 65 \% \\ \hline
        +5 nm & 57 \% \\ \hline
    \end{tabular}
    \end{minipage}
    \caption{Sorter efficiency $\eta_\text{rgb}$ for the final nanopillar-based (left) and freeform (right) lens designs (0 nm error), and for designs with thicker (positive errors) or thinner (negative errors) solid features.}
    \label{tab:robustness-thickness}
\end{table}

Table~\ref{tab:robustness-angle} shows how focusing efficiency changes with respect to the incident angle. Both designs show a significant decrease in efficiency under oblique incidence, with the efficiency dropping to approximately the color-filter level at an incident angle as small as $5^\circ$. This may be insufficient for many practical applications. To ensure robustness to oblique incidence, the scattering properties at nonzero incidence angles would need to be included in the objective function, requiring additional simulations for each objective-function evaluation. However, this increases the computational cost of both rigorous simulations and surrogate-based optimization. The surrogate modeling approach therefore remains advantageous.

\begin{table}[htb]
    \centering
    \begin{minipage}{0.4\linewidth}
        \centering
        Nanopillars
        \medskip

        \begin{tabular}{|c|c|}
        \hline
        Angle of incidence & $\eta_{rgb}$ \\ \hline
        0$^\circ$ & 45 \% \\ \hline
        2.5$^\circ$ & 40 \% \\ \hline
        5$^\circ$ & 34 \% \\ \hline
        7.5$^\circ$ & 26 \% \\ \hline
        10$^\circ$ & 19 \% \\ \hline
    \end{tabular}
    \end{minipage}
    \begin{minipage}{0.4\linewidth}
        \centering
        Freeform
        \medskip

        \begin{tabular}{|c|c|}
        \hline
        Angle of incidence & $\eta_{rgb}$ \\ \hline
        0$^\circ$ & 65 \% \\ \hline
        2.5$^\circ$ & 51 \% \\ \hline
        5$^\circ$ & 35 \% \\ \hline
        7.5$^\circ$ & 24 \% \\ \hline
        10$^\circ$ & 22 \% \\ \hline
    \end{tabular}
    \end{minipage}
    \caption{Sorter efficiency $\eta_\text{rgb}$ for the final nanopillar-based (left) and freeform (right) lens designs at different angles of incidence.}
    \label{tab:robustness-angle}
\end{table}

\end{document}